\documentclass[11pt,a4paper]{article}
\usepackage[T1]{fontenc}
\usepackage[utf8]{inputenc}
\usepackage{lmodern}
\usepackage{amsmath,amssymb,amsthm}
\usepackage{hyperref} 
\usepackage[margin=1in]{geometry}
\usepackage{array,booktabs}
\theoremstyle{definition}
\newtheorem{definition}{Definition}[section]
\theoremstyle{plain}
\newtheorem{conjecture}[definition]{Conjecture}
\newtheorem{proposition}[definition]{Proposition}
\newtheorem{lemma}[definition]{Lemma}
\newtheorem{theorem}[definition]{Theorem}
\newtheorem{corollary}[definition]{Corollary}
\newif\ifplanningnotes
\planningnotestrue

\usepackage{algpseudocode}
\usepackage{algorithm}

\usepackage{tikz}

\title{Vertex-Weighted Graph Burning: Bounds and Algorithms}
\author{%
  Ali Abdoli Masinan\textsuperscript{1},
  Ayda Ataiy\textsuperscript{1},
  Hourieh Mehrabiun\textsuperscript{2}\\
  and Mohammad Reza Rahmani\textsuperscript{1}\\[0.6em]
  \small \textsuperscript{1}Department of Mathematical Sciences,\\
  \small Sharif University of Technology, Tehran, Iran\\[0.3em]
  \small \textsuperscript{2}Institute for Research in Fundamental Sciences (IPM), Tehran, Iran%
}
\date{}

\begin{document}
\maketitle
\begin{abstract}
In classical graph burning, every vertex passes the fire to its
neighbors one round after activation. We allow each vertex to have
its own positive integer transmission delay and ask how quickly
the whole graph can be reached when at most one new source is
chosen per round. Let $b_w(G)$ be the minimum number of rounds
needed to activate every vertex of an $n$-vertex graph $G$.
Even a star with average delay below two can require $n-1$ rounds.
For connected graphs with maximum delay $w_{\max}$, we prove
$b_w(G)<2\sqrt{nw_{\max}}$. We conjecture that
$\lceil\sqrt{nw_{\max}}\rceil$ rounds suffice and prove this bound
for graphs with a Hamiltonian path. By comparing weighted burning
with ordinary burning on a subdivision of a spanning tree, we obtain
the asymptotically sharp upper bound
$b_w(G)\leq(1+o(1))\sqrt{nw_{\max}}$ when $n\to\infty$ and
$w_{\max}=o(n)$. We also use the directed distance induced by the
delays to construct burning schedules. On general graphs, our
deterministic polynomial-time algorithm achieves an approximation
ratio below $4.314$ for arbitrary delays and below $2.314$ for
uniform delays. On forests, we obtain a polynomial-time
$2$-approximation. On proper interval graphs, we construct an
optimal schedule in $O\bigl(n^2+b_w(G)2^{b_w(G)}\bigr)$ time
after reading the input weights.
\end{abstract}

\section{Introduction}
\label{sec:introduction}

Suppose an organizer can notify one person directly in each round
while earlier recipients pass an announcement on to their contacts.
Should the organizer start with a well-connected person who is slow
to forward the message, or contact some of that person's neighbors
directly? In an email experiment, Iribarren and Moro~\cite{IribarrenMoro2009}
observed that people who received the same message varied widely
in how long they took to forward it.

In classical graph burning, studied by Bonato, Janssen, and
Roshanbin~\cite{Bonato2014Model,Bonato2016How} as a model of social
contagion, one may choose a new source in each round. Every vertex
reached in one round passes the fire to its neighbors in the next.
We allow each vertex $v$ to have its own positive integer delay
$w(v)$. A vertex activated in round $t$ transmits to all its
neighbors in round $t+w(v)$. The \emph{vertex-weighted burning
number} $b_w(G)$ is the minimum number of rounds needed to activate
every vertex of $G$. At that point everyone has received the
announcement, even if some recipients have yet to forward it.
When all vertex weights are $1$, the process reduces to ordinary
graph burning, and $b_w(G)$ equals the ordinary burning number $b(G)$.

In ordinary burning, a path on $n$ vertices takes exactly
$\lceil\sqrt{n}\rceil$ rounds, and Bonato, Janssen, and
Roshanbin~\cite{Bonato2016How} conjectured that this many rounds
suffice for every connected graph of order $n$. A natural weighted analogue would replace $n$ by the sum of vertex weights $W(G)$. However, as we demonstrate in Section 3 using a weighted star graph, no constant multiple of $\sqrt{W(G)}$ bounds $b_w(G)$ for all connected graphs. We ask how large the burning number can be when vertices have
different delays and how efficiently we can construct short
burning schedules.

\paragraph{Our approach and results.}
Along a path, the fire incurs a delay at each vertex it leaves.
Minimizing the sum of these delays over paths gives a directed
weighted distance. The weighted distance from a source to a vertex gives the number of rounds the fire needs to reach that vertex.

Let $w_{\max}$ be the largest vertex weight. For every connected
graph of order $n$, we prove $b_w(G)<2\sqrt{nw_{\max}}$.
We conjecture that $\lceil\sqrt{nw_{\max}}\rceil$ rounds suffice
and prove this bound for graphs with a Hamiltonian path.
For every sequence of connected graphs with $n\to\infty$ and
$w_{\max}=o(n)$, we obtain
\[
    b_w(G)\leq(1+o(1))\sqrt{nw_{\max}}.
\]
The leading constant is best possible, as paths with unit weights
show.

Spanning trees allow us to compare the weighted and ordinary
processes. Extending a result of Bonato, Janssen, and
Roshanbin~\cite{Bonato2016How}, we show that for any schedule
that activates a connected graph, some spanning tree gives every
vertex the same first activation time under that schedule.
For the asymptotic bound, we replace each edge of a spanning tree
by a path of $w_{\max}$ edges. A burning schedule on the resulting
unweighted tree can then be transferred back to the weighted graph,
allowing us to apply the bound of Norin and
Turcotte~\cite{NorinTurcotte2024}.

Finding an optimal schedule is NP-hard even on disjoint unions of
paths with unit weights~\cite{Bessy2017Hard}. Our deterministic
$O(n^4)$-time algorithm achieves an approximation ratio below $4.314$
for arbitrary delays and recovers Lieskovsk\'y's guarantee of a ratio
below $2.314$ for uniform delays~\cite{Lieskovsky2025Deterministic}.
Even for uniform delays, no polynomial-time algorithm can guarantee
a constant ratio below $2$ unless $P=NP$~\cite[Theorem~7.3]{LieskovskySgallFeldmann2023}.

On forests, we obtain a $2$-approximation in $O(n^2\log n)$ time.
For each radius it tests, the algorithm finds a smallest set of
centers whose weighted neighborhoods of that radius cover the forest.
It chooses the radius to balance the number of rounds needed to
select these centers as sources against the time needed for the
fire to spread from them. For ordinary burning, polynomial-time approximation schemes are known
for forests~\cite{Martinsson2023Approx} and, more generally, for
graphs of bounded treewidth~\cite{LieskovskySgall2022Treewidth}.

On proper interval graphs, computing the optimum remains NP-hard
even when the graph is connected and every weight is one~\cite{AntonyEtAl2024}. These graphs nevertheless admit a vertex ordering in which every
weighted neighborhood forms an interval of consecutive vertices.
By tracking the longest initial segment of this ordering that can
be covered with a given set of radii, we construct an optimal
schedule in $O\bigl(n^2+b_w(G)2^{b_w(G)}\bigr)$ time. All running times are measured after reading the input weights.

\paragraph{Related work.}
Bonato~\cite{Bonato2021Survey} surveys classical graph burning.
The closest algorithmic comparison is burning with edge lengths,
studied by Lieskovsk\'y, Sgall, and Feldmann~\cite{LieskovskySgallFeldmann2023}. If every vertex waits $q$ rounds before passing on the fire, the fire
spreads exactly as it would if every edge had length $q$. When vertex delays vary, the fire can take longer to cross an edge
in one direction than in the other. Our general algorithm adapts
Lieskovsk\'y's deterministic procedure for updating a list of
proposed sources~\cite{Lieskovsky2025Deterministic} to account
for this asymmetry.

For a positive integer $q$, Mondal et al.~\cite{MondalEtAl2022}
allow up to $q$ new sources per round, with one round of propagation
per edge. Write
$b_q(G)$ for the minimum completion time in this model. Gorain et al.~\cite{GorainEtAl2023Geometric} showed that for every
fixed $q\geq1$, computing $b_q(G)$ is NP-hard even on connected
interval graphs. We show
that when all vertices have weight $q$, grouping the weighted rounds
into blocks of length $q$ gives $b_q(G)=\lceil b_w(G)/q\rceil$.

\paragraph{Organization.}
Section~\ref{sec:vertex-weighted-burning} develops the weighted
model. Sections~\ref{sec:weighted-burning-bounds} and~\ref{sec:algorithms}
give the general bounds and the algorithms, respectively.
Appendix~\ref{app:additional-algorithms} contains further algorithmic
results and implementation details. Appendix~\ref{sec:ExactFormulas}
treats complete multipartite graphs, paths, cycles, and connected
subtrees, and Appendix~\ref{sec:grid-lower-bounds} gives bounds for
multidimensional grids.

\section{Vertex-weighted burning}
\label{sec:vertex-weighted-burning}

All graphs considered throughout the paper are simple, undirected and finite, unless explicitly stated otherwise. For a nonempty graph $G=(V,E)$, we write $n=|V|$ and $m=|E|$ for its numbers of vertices and edges, respectively. We denote the open and closed neighborhoods of a vertex $v$ by $N(v)$ and $N[v]$, respectively, and its degree by $\deg(v)$. For $S\subseteq V$, we write $G[S]$ for the subgraph induced by $S$. Ordinary graph distance is denoted by $d_G(u,v)$, or simply $d(u,v)$ when the graph is clear. We take this distance to be $+\infty$ between vertices in different components. The ordinary burning number is denoted by $b(G)$. We write $C_n$ for the cycle on $n$ vertices. Vertex weights are given by a function $w\colon V\to\mathbb{Z}_{>0}$, and we write $w_{\min}=\min_{v\in V}w(v)$ and $w_{\max}=\max_{v\in V}w(v)$. Subgraphs inherit the vertex weights unless stated otherwise.

\begin{definition}[Vertex-weighted burning]
\label{def:weighted-burning}
Let $G=(V,E)$ be a nonempty graph with vertex weights $w\colon V\to\mathbb{Z}_{>0}$. Initially, all vertices are inactive, and the process proceeds in rounds $1,2,\ldots$. In each round, at most one vertex that is inactive at the start of the round may be selected as a \emph{source} and activated immediately.

When a vertex $v$ is first activated, either as a source or by transmission from a neighbor, it is assigned remaining resistance $w(v)$. This resistance decreases by one in each subsequent round until it reaches zero. In that round, $v$ becomes \emph{burned} and transmits fire to all its neighbors, activating any that are still inactive. Thus, a vertex first activated in round $t$ transmits in round $t+w(v)$; its resistance is not decreased in its activation round.

Source selection and transmission in a round occur concurrently. Once activated, a vertex remains active, and subsequent arrivals of fire do not change its remaining resistance. A burned vertex remains burned, with zero resistance.

A \emph{legal burning schedule} specifies the source selected in each round, if any, subject to these rules. The process is complete when all vertices have been activated. The \emph{vertex-weighted burning number} $b_w(G)$ is the minimum completion round over all legal burning schedules. Completion does not require every vertex to be burned.
\end{definition}

\begin{figure}[htbp]
\centering
\tikzset{
  wbvertex/.style={
    circle, draw=black, line width=0.6pt,
    minimum size=5.5mm, inner sep=0pt, font=\small
  },
  wbinactive/.style={wbvertex, fill=white},
  wbactive/.style={wbvertex, fill=black!25},
  wbburned/.style={wbvertex, fill=black, text=white}
}

\newcommand{\burningpanel}[3]{%
  \begin{tikzpicture}[x=0.85cm, y=1cm]
    \node[font=\small] at (3,0.7) {End of round $#1$};

    \foreach \i in {1,...,7}{
      \coordinate (p\i) at ({\i-1},0);
    }
    \foreach \i [evaluate=\i as \j using int(\i+1)] in {1,...,6}{
      \draw[line width=0.6pt] (p\i) -- (p\j);
    }

    \foreach \i/\state/\resistance in {#3}{
      \node[wb\state] at (p\i) {$\resistance$};
      \node[font=\scriptsize, below=4.5mm] at (p\i) {$v_{\i}$};
    }

    \ifnum#2>0\relax
      \draw[line width=0.6pt] (p#2) circle[radius=3.7mm];
    \fi
  \end{tikzpicture}%
}

\begin{tabular}{@{}c@{\hspace{10mm}}c@{}}
\burningpanel{1}{3}{
  1/inactive/{}, 2/inactive/{}, 3/active/2,
  4/inactive/{}, 5/inactive/{}, 6/inactive/{}, 7/inactive/{}
}
&
\burningpanel{2}{7}{
  1/inactive/{}, 2/inactive/{}, 3/active/1,
  4/inactive/{}, 5/inactive/{}, 6/inactive/{}, 7/active/2
}
\\[8mm]
\burningpanel{3}{1}{
  1/active/2, 2/active/2, 3/burned/0,
  4/active/1, 5/inactive/{}, 6/inactive/{}, 7/active/1
}
&
\burningpanel{4}{0}{
  1/active/1, 2/active/1, 3/burned/0,
  4/burned/0, 5/active/2, 6/active/2, 7/burned/0
}
\end{tabular}

\caption{A burning schedule on $P_7$ with $w(v_4)=1$ and all other
weights equal to $2$. White, gray, and black vertices are inactive,
active but unburned, and burned, respectively. Numbers indicate
remaining resistance, and a double outline marks the source selected
in that round.}
\label{fig:weighted-burning-example}
\end{figure}
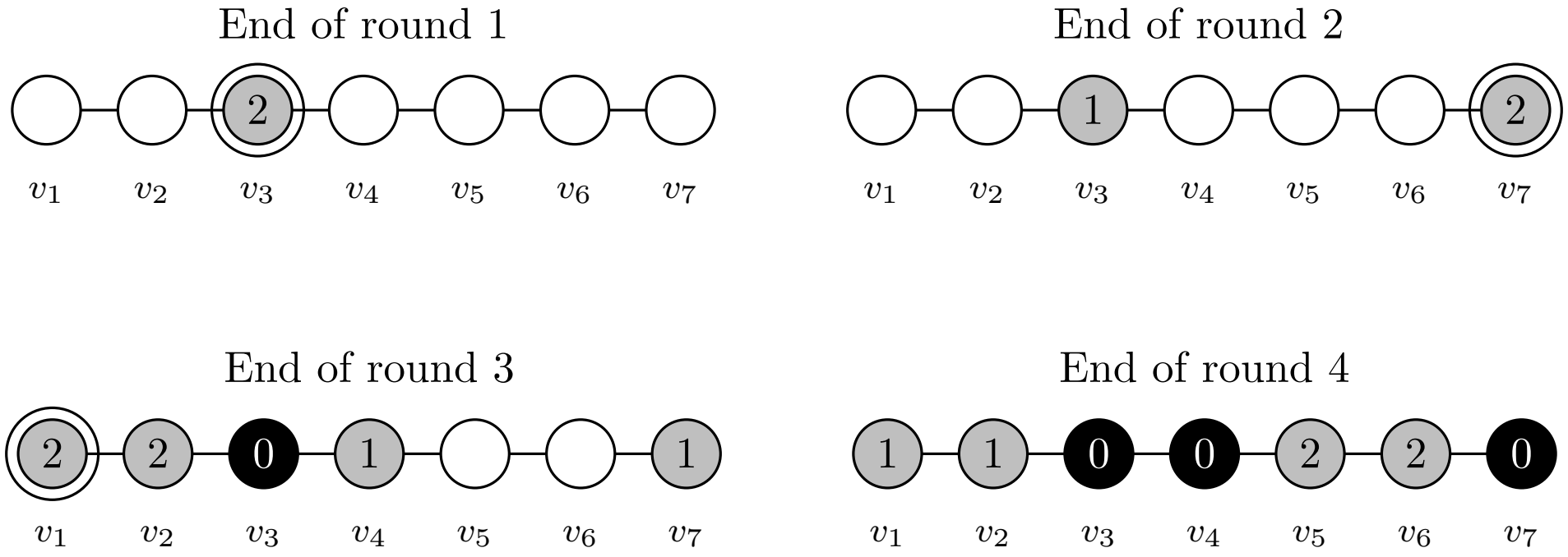

Figure~\ref{fig:weighted-burning-example} illustrates the
process on the path $P_7=v_1\cdots v_7$, where $w(v_4)=1$
and every other vertex has weight $2$.
Select $v_3$, $v_7$, and $v_1$ as sources in rounds
$1$, $2$, and $3$, respectively, and select no source
in round $4$.
The first source, $v_3$, burns in round $3$ and activates
$v_2$ and $v_4$.
Although these two vertices are activated together,
$v_4$ burns in round $4$, while $v_2$ still has remaining
resistance $1$.
By the end of round $4$, every vertex is active, so the
process is complete, even though $v_1,v_2,v_5,v_6$
have not yet burned.

Since $G$ is nonempty and selecting an inactive vertex as a source in each round activates all vertices within at most $n$ rounds, we have $1\leq b_w(G)\leq n$.

Classical graph burning is the special case of vertex-weighted burning in which $w(v)=1$ for every $v\in V(G)$, and in this case $b_w(G)=b(G)$. Since computing the classical burning number is NP-hard~\cite{Bessy2017Hard}, computing $b_w(G)$ is NP-hard even when all vertex weights are equal to one.

We introduce a directed weighted distance to describe the time needed for fire to propagate between vertices.

\begin{definition}[Directed weighted distance]
\label{def:ordered-path-weight}
\label{def:weighted-distance}
Let $P=(v_0,\ldots,v_\ell)$, where $\ell\geq0$, be a path in $G$, traversed from $v_0$ to $v_\ell$. Its \emph{weight} in this direction is
\[
w(P)=\sum_{j=0}^{\ell-1}w(v_j).
\]
For a nontrivial path, the sum includes the starting vertex’s weight but excludes the destination’s; a trivial path has weight zero.

For vertices $u,v\in V(G)$, the \emph{directed weighted distance} from $u$ to $v$ is
\[
d_w(u,v)=\min\{w(P):P\text{ is a path in }G\text{ traversed from }u\text{ to }v\},
\]
where the minimum of the empty set is taken to be $+\infty$; thus, $d_w(u,v)=+\infty$ when $u$ and $v$ lie in different connected components.
\end{definition}

For a subgraph $H$ of $G$ and vertices $u,v\in V(H)$, we write $d_w^H(u,v)$ for the same minimum restricted to paths contained in $H$, with the inherited vertex weights.

The directed weighted distance need not be symmetric, but it is an extended quasi-metric. The following proposition establishes this fact and records two further properties of \(d_w\).

\begin{proposition}
\label{prop:weighted-distance-properties}
Let $u,v,z\in V(G)$.
\begin{enumerate}
    \item The distance $d_w$ is an extended quasi-metric on $V(G)$.
    That is, $d_w(u,v)\geq 0$, with equality if and only if $u=v$, and
    \[
    d_w(u,z)\leq d_w(u,v)+d_w(v,z).
    \]

    \item The distances in the two directions satisfy
    \[
    d_w(u,v)+w(v)=d_w(v,u)+w(u).
    \]

    \item The weighted and ordinary distances satisfy
    \[
    w_{\min}d(u,v)\leq d_w(u,v)\leq w_{\max}d(u,v).
    \]
    In particular, if every vertex has weight $q$, then
    $d_w(u,v)=q\,d(u,v)$.
\end{enumerate}
\end{proposition}

\begin{proof}
\textit{(1)}
By Definition~\ref{def:ordered-path-weight}, the trivial path has
weight zero and every nontrivial path has positive weight. Hence
$d_w(u,v)=0$ exactly when $u=v$.

For the triangle inequality, if either term on the right is infinite,
the inequality holds. Otherwise, join minimum-weight paths from $u$
to $v$ and from $v$ to $z$. If a vertex is visited twice, remove the
part between the two visits. Repeating this step gives a path from
$u$ to $z$ of weight at most $d_w(u,v)+d_w(v,z)$.

\textit{(2)}
If $u=v$, the identity is immediate. If $u$ and $v$ are in
different components, both sides are infinite. Otherwise, reversing
any path from $u$ to $v$ keeps its internal vertices and replaces
the contribution $w(u)$ by $w(v)$. Every path from $v$ to $u$
is obtained this way, so the minimum path weight changes by
$w(v)-w(u)$.

\textit{(3)}
If $u$ and $v$ are in different components, all three terms in the
inequality are infinite. Otherwise, every path with $\ell$ edges has
weight between $\ell w_{\min}$ and $\ell w_{\max}$. Every path from
$u$ to $v$ has at least $d(u,v)$ edges, giving the lower bound.
A path with exactly $d(u,v)$ edges gives the upper bound. If every
vertex has weight $q$, the two bounds are equal.
\end{proof}

\begin{definition}[Weighted $k$-neighborhood]
\label{def:weighted-neighborhood}
For a vertex $v\in V(G)$ and a nonnegative integer $k$, the \emph{weighted $k$-neighborhood} of $v$ is
\[
N_w(v,k)=\{u\in V(G):d_w(v,u)\leq k\}.
\]
\end{definition}

Janssen~\cite[Section~2]{Janssen2020Directed} characterized burning
on directed graphs using covers by out-neighborhoods. The following
lemma gives the corresponding characterization for vertex delays.
A source $x$ selected in round $i\leq B$ can reach every vertex
in $N_w(x,B-i)$ by round $B$.

\begin{lemma}
\label{lem:weighted-cover-normalization}
Let $G$ be a nonempty vertex-weighted graph and let $B\geq1$ be an integer. Then $b_w(G)\leq B$ if and only if there exist vertices $x_1,\ldots,x_B\in V(G)$, not necessarily distinct, such that
\[
V(G)=\bigcup_{i=1}^{B}N_w(x_i,B-i).
\]
\end{lemma}

\begin{proof}
Suppose $b_w(G)\leq B$, and take a legal burning schedule completing in $b_w(G)$ rounds. For $1\leq i\leq B$, let $x_i$ be the source selected in round $i$, if any, and choose $x_i$ arbitrarily in $V(G)$ otherwise. Every vertex $v\in V(G)$ is reached from some source $x_i$ along a path of weight at most $b_w(G)-i\leq B-i$, and therefore belongs to $N_w(x_i,B-i)$. Hence
\[
V(G)=\bigcup_{i=1}^{B}N_w(x_i,B-i).
\]
Conversely, suppose the stated neighborhoods cover $V(G)$. In round $i$, select $x_i$ if it is inactive at the start of the round, and select no source otherwise. Thus, each $x_i$ is activated by round $i$. Every vertex $v\in N_w(x_i,B-i)$ is then activated by round $i+d_w(x_i,v)\leq B$. Since every vertex belongs to at least one of these neighborhoods, this legal schedule completes by round $B$.
\end{proof}

Following Mondal et al.~\cite{MondalEtAl2022}, we consider a generalization of classical graph burning called the $q$-burning process, where $q$ is a positive integer. All vertices are initially inactive. In each round, up to $q$ vertices that are inactive at the start of the round may be selected as sources and activated immediately. Each vertex first activated in round $r$ activates its inactive neighbors in round $r+1$. The \emph{$q$-burning number} $b_q(G)$ is the minimum number of rounds needed to activate all vertices of $G$.

When all vertex weights equal $q$, the following theorem expresses the burning number of this process in terms of $b_w(G)$. The proof uses the covering characterization to group rounds into blocks of length $q$.

\begin{theorem}
\label{thm:uniform-weight-q-burning}
Let $G$ be a nonempty graph whose vertices all have weight $q$,
where $q$ is a positive integer. Then
\[
b_q(G)=\left\lceil\frac{b_w(G)}{q}\right\rceil.
\]
\end{theorem}

\begin{proof}
Fix a positive integer $t$. By
Lemma~\ref{lem:weighted-cover-normalization}, $b_w(G)\leq qt$
if and only if there are vertices $x_1,\ldots,x_{qt}$ such that
the weighted neighborhoods $N_w(x_i,qt-i)$ cover $V(G)$.
By Proposition~\ref{prop:weighted-distance-properties}\textup{(3)},
$d_w(x_i,v)=q\,d(x_i,v)$, so $N_w(x_i,qt-i)$ is the ordinary
closed neighborhood of $x_i$ of radius $\lfloor(qt-i)/q\rfloor$.
Writing $i=q(s-1)+j$ with $1\leq s\leq t$ and $1\leq j\leq q$ gives
\[
\left\lfloor\frac{qt-i}{q}\right\rfloor=t-s.
\]
Thus the cover has $q$ positions of radius $t-s$ for each
$s=1,\ldots,t$.

A $q$-burning process that completes by round $t$ gives such a
cover. Each source selected in round $s$ reaches its closed
neighborhood of radius $t-s$ by round $t$, and any unused
positions can be filled with arbitrary vertices. Conversely,
given such a cover, in round $s$ select each distinct center
assigned to that round that is inactive at its start. All
assigned centers are then active by round $s$, so the cover
guarantees that every vertex is active by round $t$.

Therefore $b_w(G)\leq qt$ if and only if $b_q(G)\leq t$.
Taking the least such $t$ gives the claimed equality.
\end{proof}

\section{Bounds on the weighted burning number}
\label{sec:weighted-burning-bounds}

We seek upper bounds on the weighted burning number in terms of the order and vertex weights of a connected graph. The classical burning number conjecture of Bonato, Janssen, and Roshanbin~\cite{Bonato2016How} asserts that every connected graph of order $n$ satisfies $b(G)\leq\lceil\sqrt{n}\rceil$. A natural weighted analogue would replace $n$ by the total vertex weight $W(G)=\sum_{v\in V(G)}w(v)$, giving
\[
b_w(G)\leq\left\lceil\sqrt{W(G)}\right\rceil.
\]
However, this inequality fails even for stars.

Let $S_n=K_{1,n-1}$, where $n\geq5$, have center weight $n$ and all leaf weights $1$. Since the center cannot transmit before round $n+1$, completion in fewer than $n-1$ rounds would require selecting all $n-1$ leaves as sources, which is impossible. Conversely, selecting the leaves as sources in successive rounds activates the center in round $2$ and completes the process in $n-1$ rounds. Hence
\[
b_w(S_n)=n-1,
\qquad
W(S_n)=2n-1.
\]
Since $2n-1\leq(n-2)^2$ for $n\geq5$, we obtain
\[
b_w(S_n)=n-1>
\left\lceil\sqrt{2n-1}\right\rceil
=\left\lceil\sqrt{W(S_n)}\right\rceil.
\]
Moreover,
\[
\frac{b_w(S_n)}{\sqrt{W(S_n)}}
=\frac{n-1}{\sqrt{2n-1}}
\longrightarrow\infty
\qquad(n\longrightarrow\infty).
\]
Thus no bound $b_w(G)\leq C\sqrt{W(G)}$ holds for all connected vertex-weighted graphs with an absolute constant $C$.

We now turn to upper bounds in terms of $n$ and $w_{\max}$, which retain the square-root form of bounds for classical graph burning. For classical burning, Bonato, Janssen, and
Roshanbin~\cite[Corollary~2.5]{Bonato2016How} showed that
the burning number of a connected graph is the minimum
of the burning numbers of its spanning trees. The following
theorem extends this equality to vertex-weighted graphs.
It also shows that, for every legal schedule that activates
the whole graph, a spanning tree can be chosen on which
each vertex is first activated in the same round.

\begin{theorem}[Spanning-tree reduction]
\label{thm:spanning-tree-reduction}
Let $G$ be a nonempty connected vertex-weighted graph.
Then
\[
b_w(G)=\min\{b_w(T):T\text{ is a spanning tree of }G\},
\]
where each spanning tree inherits the vertex weights
of $G$. Moreover, for every legal burning schedule
that activates all vertices of $G$, there is a spanning
tree on which the same schedule is legal and gives
every vertex the same first activation round.
\end{theorem}

\begin{proof}
Every path in a spanning tree $T$ is also a path in
$G$ with the same weight. Hence a cover of $T$ by
weighted neighborhoods gives a cover of $G$ with
the same centers and radii. By
Lemma~\ref{lem:weighted-cover-normalization},
\[
b_w(G)\leq b_w(T)
\]
for every spanning tree $T$ of $G$.

Now fix a legal burning schedule on $G$ that activates
all vertices, and let $\tau(v)$ be the first activation
round of $v$. For each vertex $v$ not selected as a
source, choose a neighbor $p(v)$ whose transmission
first activated $v$, and retain the edge $p(v)v$.
Then
\[
\tau(v)=\tau(p(v))+w(p(v))>\tau(p(v)).
\]

The retained edges form a forest. Otherwise, choose
a vertex $v$ with the latest activation round on a
cycle of retained edges. Both neighbors of $v$ on
the cycle were activated earlier, so both incident
cycle edges must have been chosen for $v$. This
contradicts the choice of at most one edge for
each vertex.

Since $G$ is connected, extend this forest to a
spanning tree $T$. We show by induction on the rounds
that the same source choices are legal on $T$ and
preserve every first activation round.

Suppose the activation rounds agree through round
$t-1$. The same vertices are then inactive at the
start of round $t$, so any source selected on $G$
in this round can also be selected on $T$.
Every vertex transmitting in round $t$ was activated
earlier, since the weights are positive. By induction,
it therefore transmits in the same round in both
graphs.

Because $T$ is a subgraph of $G$, every vertex newly
activated on $T$ in round $t$ is also activated on
$G$ in that round. Conversely, if a vertex $v$ is
first activated on $G$ in round $t$, it is either
the selected source or receives fire from $p(v)$.
In the latter case, $p(v)$ also transmits in round
$t$ on $T$, and the edge $p(v)v$ belongs to $T$.
Thus the same vertices are first activated in
round $t$, completing the induction.

Applying this construction to an optimal schedule
on $G$ gives a spanning tree $T$ with
$b_w(T)\leq b_w(G)$. Since the reverse inequality
holds for every spanning tree, this $T$ attains
the stated minimum.
\end{proof}

Distance domination in a spanning tree gives our first general upper bound. We adapt the argument of Bonato, Janssen, and Roshanbin~\cite[Corollary~2.15]{Bonato2016How} for classical graph burning. If every vertex is at ordinary distance at most $k$ from a chosen set, then once that set is active, at most $kw_{\max}$ further rounds suffice to complete the process.

\begin{theorem}
\label{thm:domination-burning-upper-bound}
Let $G$ be a connected vertex-weighted graph of order $n$. Then
\[
b_w(G)\leq
\min_{\substack{0\leq k\leq n-1\\ k\in\mathbb{Z}}}
\left\{
\left\lfloor\frac{n}{k+1}\right\rfloor+kw_{\max}
\right\}.
\]
In particular,
\[
b_w(G)<2\sqrt{nw_{\max}}.
\]
\end{theorem}

\begin{proof}
For $k=0$, the bound follows from $b_w(G)\leq n$.
Fix an integer $1\leq k\leq n-1$. By a theorem of Meir and
Moon~\cite[Theorem~5]{MeirMoon1975}, applied to a spanning tree
of $G$, there is a set $D\subseteq V(G)$ with
$|D|\leq\lfloor n/(k+1)\rfloor$ such that every vertex of $G$
is at ordinary graph distance at most $k$ from $D$.

Consider the vertices of $D$ in any order, one per round,
selecting each as a source if it is inactive at the start
of that round. By round $|D|$, all vertices of $D$ are active.
Propagation along a path of at most $k$ edges takes at most
$kw_{\max}$ rounds, so
\[
b_w(G)\leq |D|+kw_{\max}
\leq \left\lfloor\frac{n}{k+1}\right\rfloor+kw_{\max}.
\]
Taking the minimum over $k$ proves the first bound.

Finally, choose $k=\lceil\sqrt{n/w_{\max}}\rceil-1$.
Then $0\leq k\leq n-1$ and
$k<\sqrt{n/w_{\max}}\leq k+1$, giving
\[
b_w(G)\leq
\left\lfloor\frac{n}{k+1}\right\rfloor+kw_{\max}
\leq \sqrt{nw_{\max}}+kw_{\max}
<2\sqrt{nw_{\max}}.
\]
\end{proof}

The preceding theorem gives an upper bound of order $\sqrt{nw_{\max}}$. Motivated by the classical burning number conjecture, we propose the following sharper bound.

\begin{conjecture}
\label{conj:1}
Let $G$ be a connected vertex-weighted graph of order $n$. Then
\[
b_w(G)\leq\left\lceil\sqrt{nw_{\max}}\right\rceil.
\]
\end{conjecture}

Conjecture~\ref{conj:1} holds for graphs with a Hamiltonian
path; see Corollary~\ref{cor:hamiltonian-weighted-bound}
in Appendix~\ref{sec:ExactFormulas}.

By Theorem~\ref{thm:spanning-tree-reduction} and
Lemma~\ref{lem:weighted-cover-normalization}, passing to a
spanning tree and increasing every vertex weight to $w_{\max}$
cannot decrease the burning number. Thus, it suffices to prove
Conjecture~\ref{conj:1} for uniformly weighted trees.
Since the case $w_{\max}\geq n$ follows from $b_w(G)\leq n$,
we need only consider trees of order $n\geq2$ with common
vertex weight $1\leq W<n$.

The following lemma allows us to apply upper bounds for classical graph burning to the weighted setting. We replace each edge of a spanning tree by a path of $w_{\max}$ edges, then move each source in the resulting subdivision to a nearest original vertex. Each source moves by at most $\lfloor w_{\max}/2\rfloor$ edges, and allowing this many additional rounds suffices to complete the weighted burning process.

\begin{lemma}
\label{lem:subdivision-transfer}
Let $G$ be a connected vertex-weighted graph of order $n\geq2$.
Let $T$ be any spanning tree of $G$, and let $H$ be the unweighted
tree obtained from $T$ by replacing each edge with a path of
$w_{\max}$ edges. Then
\[
b_w(G)\leq b(H)+\left\lfloor\frac{w_{\max}}{2}\right\rfloor.
\]
\end{lemma}

\begin{proof}
Take an ordinary burning sequence $x_1,\ldots,x_{b(H)}$ of $H$.
For each $i$, choose an original vertex $y_i\in V(T)$
nearest to $x_i$ in $H$. Since each edge of $T$ is replaced
by a path of $w_{\max}$ edges, we have
$d_H(x_i,y_i)\leq\lfloor w_{\max}/2\rfloor$.

Fix $v\in V(G)$. Since $x_1,\ldots,x_{b(H)}$ burns $H$,
there is an index $i$ such that $d_H(x_i,v)\leq b(H)-i$.
By Proposition~\ref{prop:weighted-distance-properties}(3)
and the construction of $H$,
\[
\begin{aligned}
d_w(y_i,v)
&\leq w_{\max}d_G(y_i,v)
\leq w_{\max}d_T(y_i,v)\\
&=d_H(y_i,v)
\leq d_H(y_i,x_i)+d_H(x_i,v)\\
&\leq b(H)+\left\lfloor\frac{w_{\max}}{2}\right\rfloor-i.
\end{aligned}
\]
Thus the neighborhoods
$N_w(y_i,b(H)+\lfloor w_{\max}/2\rfloor-i)$,
for $1\leq i\leq b(H)$, cover $V(G)$.
Extend $y_1,\ldots,y_{b(H)}$ to a sequence of length
$b(H)+\lfloor w_{\max}/2\rfloor$ by choosing the remaining
vertices arbitrarily. Lemma~\ref{lem:weighted-cover-normalization}
now gives
\[
b_w(G)\leq b(H)+\left\lfloor\frac{w_{\max}}{2}\right\rfloor.
\]
\end{proof}

Combining Lemma~\ref{lem:subdivision-transfer} with the upper bound of Bastide et al.~\cite{Bastide2023Improved} gives the following explicit estimate.

\begin{corollary}
\label{cor:subdivision-finite-bound}
Let $G$ be a connected vertex-weighted graph of order $n\geq2$. Then
\[
b_w(G)\leq
\min\left\{
n,\;
\sqrt{\frac{4((n-1)w_{\max}+1)}{3}}
+1+\left\lfloor\frac{w_{\max}}{2}\right\rfloor
\right\}.
\]
\end{corollary}

\begin{proof}
Let $H$ be the subdivided tree constructed in
Lemma~\ref{lem:subdivision-transfer}. Since
$|V(H)|=(n-1)w_{\max}+1$, the bound of Bastide et al. gives
\[
b(H)\leq\sqrt{\frac{4|V(H)|}{3}}+1
=\sqrt{\frac{4((n-1)w_{\max}+1)}{3}}+1.
\]
The result follows from Lemma~\ref{lem:subdivision-transfer}
and the trivial bound $b_w(G)\leq n$.
\end{proof}

The following theorem establishes the conjectured leading constant $1$ when $w_{\max}=o(n)$. It follows by combining Lemma~\ref{lem:subdivision-transfer} with the asymptotic bound of Norin and Turcotte~\cite{NorinTurcotte2024}.

\begin{theorem}
\label{thm:asymptotic-burning-bound}
For any sequence of connected vertex-weighted graphs with
$n\to\infty$ and $w_{\max}=o(n)$,
\[
b_w(G)\leq(1+o(1))\sqrt{nw_{\max}}.
\]
The leading constant $1$ is asymptotically best possible.
\end{theorem}

\begin{proof}
Let $T$ be a spanning tree of $G$, and construct $H$ as in
Lemma~\ref{lem:subdivision-transfer}. Then
$|V(H)|=(n-1)w_{\max}+1\geq n$, so $|V(H)|\to\infty$.
By a theorem of Norin and Turcotte~\cite[Theorem~1.2]{NorinTurcotte2024},
\[
b(H)\leq(1+o(1))\sqrt{|V(H)|}.
\]
Applying Lemma~\ref{lem:subdivision-transfer}, we obtain
\[
b_w(G)\leq
(1+o(1))\sqrt{(n-1)w_{\max}+1}
+\left\lfloor\frac{w_{\max}}{2}\right\rfloor.
\]
Since $(n-1)w_{\max}+1\leq nw_{\max}$ and
$w_{\max}/\sqrt{nw_{\max}}=\sqrt{w_{\max}/n}\to0$,
we obtain
\[
b_w(G)\leq(1+o(1))\sqrt{nw_{\max}}.
\]

To see that the leading constant is best possible, consider
a path $P_n$ with every vertex assigned weight $1$.
Each weighted neighborhood of radius $j$ contains at most
$2j+1$ vertices. Lemma~\ref{lem:weighted-cover-normalization}
therefore gives
\[
n\leq\sum_{j=0}^{b_w(P_n)-1}(2j+1)=b_w(P_n)^2.
\]
Thus $b_w(P_n)\geq\sqrt{n}=\sqrt{nw_{\max}}$.
Since $w_{\max}=1=o(n)$, the leading constant cannot be reduced.
\end{proof}

\section{Algorithms for burning vertex-weighted graphs}
\label{sec:algorithms}

We now turn to algorithms for constructing short burning schedules.
We develop polynomial-time approximation algorithms for general
graphs, with a stronger guarantee for forests. For proper interval
graphs and path forests, we also give exact algorithms parameterized
by the burning number.

The following lemma shows that vertex weights larger than $n$
can be replaced by $n$ without changing the burning number.
This replacement also preserves every weighted neighborhood of
radius less than $n$, so it leaves unchanged all the neighborhoods
needed by the algorithms below.

\begin{lemma}
\label{lem:weight-truncation}
Let $G$ be a nonempty graph of order $n$ with vertex weights $w$.
For each positive integer $B$, define $w_B(v)=\min\{w(v),B\}$ for
every $v\in V(G)$. Then
\[
N_{w_B}(x,r)=N_w(x,r)
\qquad
\text{for every $x\in V(G)$ and every integer $0\leq r<B$.}
\]
In particular, $b_{w_n}(G)=b_w(G)$.
\end{lemma}

\begin{proof}
Fix $x\in V(G)$ and an integer $0\leq r<B$.
By Definition~\ref{def:ordered-path-weight}, only vertices before
the destination contribute to the weight of a path. If any of these
vertices has weight at least $B$ under $w$, then the path has weight
at least $B$ under both $w$ and $w_B$. Otherwise, all contributing
weights stay the same. Thus a path has weight at most $r$ under $w$
if and only if it has weight at most $r$ under $w_B$. Hence
$N_{w_B}(x,r)=N_w(x,r)$.

The neighborhoods in the covering condition of
Lemma~\ref{lem:weighted-cover-normalization} for $T$ rounds have
radii at most $T-1$. Therefore, for every integer $1\leq T\leq B$,
we have $b_{w_B}(G)\leq T$ if and only if $b_w(G)\leq T$.

For either weight function, choosing one inactive vertex as a source
in each round until all vertices are active takes at most $n$ rounds.
Thus, when $B=n$, the two weight functions have the same least feasible
completion round, so $b_{w_n}(G)=b_w(G)$.
\end{proof}

\subsection{An approximation algorithm for general graphs}
\label{subsec:general-approximation}

We develop a deterministic approximation algorithm with ratio
below $4.314$ for arbitrary positive integer vertex weights.
Our approach adapts the queue procedure and its analysis
from Lieskovsk\'y~\cite{Lieskovsky2025Deterministic} to the
directed weighted distance. For ordinary graph burning, Lieskovsk\'y's algorithm achieves an approximation ratio below $2.314$ in polynomial time, and our algorithm retains this guarantee for uniform vertex weights. Even with uniform vertex weights, it is NP-hard to approximate
$b_w(G)$ within a factor of $2-\varepsilon$ for any fixed
$\varepsilon>0$~\cite[Theorem~7.3]{LieskovskySgallFeldmann2023}.

For a prescribed completion time $B$, vertices of weight at
least $B$ cannot transmit fire by round $B$. The following
lemma uses this restriction to identify vertices that must
be selected as sources in any schedule completing within
$B$ rounds and to describe how vertices of smaller weight
are activated.

For each integer $B\geq1$, define
\[
L_B=\{v\in V(G):w(v)\leq B-1\},
\qquad
Q_B=\{v\in V(G)\setminus L_B:N(v)\cap L_B=\varnothing\}.
\]

\begin{lemma}
\label{lem:light-source-cover}
Let $G$ be a nonempty vertex-weighted graph, and let
$B\geq1$ be an integer such that $b_w(G)\leq B$.
In every legal burning schedule completing within $B$ rounds,
each vertex of $Q_B$ is selected as a source. Moreover, for every $v\in L_B$, there is a source $x\in L_B$, selected in some round $i$,
such that
\[
d_w^{G[L_B]}(x,v)\leq B-i.
\]
In particular, $L_B$ can be covered by at most
$B-|Q_B|$ weighted neighborhoods of radius $B-1$
within $G[L_B]$.
\end{lemma}

\begin{proof}
Every vertex outside $L_B$ has weight at least $B$,
so it cannot transmit fire by round $B$. A vertex
of $Q_B$ has no neighbor in $L_B$ and therefore cannot
be activated by transmission within these rounds.
It must be selected as a source.

Now let $v\in L_B$. Its activation comes from a source
$x$, selected in some round $i$, along a path of weight
at most $B-i$. Every vertex before the destination
on this path has weight at most $B-1$, since otherwise
the path would have weight at least $B$. The destination
$v$ also belongs to $L_B$, so the entire path lies in
$G[L_B]$. This proves the distance inequality.
There are at most $B-|Q_B|$ sources in $L_B$, and their
weighted neighborhoods of radius $B-1$ cover $L_B$.
\end{proof}

We next introduce a parameter used to choose the length of
a list of proposed sources. For each integer $B\geq1$, define
\begin{equation}
\label{eq:queue-threshold}
h_B=\min\left\{
h\in\mathbb{Z}:
h>2(B-1)
\text{ and }
\sum_{r=0}^{B-1}\frac{1}{h-2r}\leq1
\right\}.
\end{equation}

The algorithm will maintain an ordered list of proposed source
vertices, with each position corresponding to a round in the
proposed burning schedule. The length of this list will be $h_B$
plus an additional term depending on the vertex weights.
Each update inserts an uncovered vertex at the beginning of the
list and moves the existing entries one position later. Since
sources placed later have less time to spread fire, previously
covered vertices may become uncovered again. The inequality
defining $h_B$ will allow us to prove that these updates eventually
produce a cover whenever $b_w(G)\leq B$.

To obtain an approximation guarantee, we also need to control
how large $h_B$ is relative to $B$. Set
\[
\alpha=\frac{2e^2}{e^2-1}<2.314.
\]
The following lemma shows that $h_B$ is well defined and gives
an upper bound of $\lfloor\alpha B\rfloor$. This estimate supplies
the constant $\alpha$ in the final approximation ratio
$\alpha+2$.

\begin{lemma}
\label{lem:queue-length-bound}
For every integer $B\geq1$, the integer $h_B$ is
well defined and satisfies
\[
h_B\leq
\min\{3B-2,\;\lfloor\alpha B\rfloor\}.
\]
\end{lemma}

\begin{proof}
The choice $h=3B-2$ satisfies
\eqref{eq:queue-threshold}, since each denominator
is at least $B$ and there are $B$ summands.
Thus $h_B$ exists and $h_B\leq3B-2$.

For the other bound, the numerical estimate of
Lieskovsk\'y~\cite[proof of Theorem~6]{Lieskovsky2025Deterministic}
gives
\[
\sum_{r=0}^{B-1}
\frac{1}{\lfloor\alpha B\rfloor-2r}\leq1.
\]
Since $\alpha>2$, we have
$\lfloor\alpha B\rfloor\geq2B>2(B-1)$.
Thus $h=\lfloor\alpha B\rfloor$ also satisfies
\eqref{eq:queue-threshold}, proving the bound.
\end{proof}

\paragraph{The queue procedure.}
The following procedure is a subroutine of our approximation
algorithm.

Let $G$ be a nonempty vertex-weighted graph, let $g\geq1$
be an integer, and fix an ordering of $V(G)$ to make the
procedure deterministic. The \emph{queue procedure} maintains an ordered list $Q=(q_1,\ldots,q_g)$ of proposed source vertices.
A vertex in position $j$ is proposed as the source for
round $j$. A position may also be empty, denoted by
$\bot$, in which case no source is proposed for that round.

A vertex $v\in V(G)$ is \emph{covered by $Q$} if there
is an index $j\in\{1,\ldots,g\}$ with $q_j\neq\bot$ such that
\[
d_w(q_j,v)\leq g-j.
\]
Here $g-j$ is the time available for propagation from
a source activated in round $j$ to reach $v$ by round $g$.

\begin{algorithmic}[1]
\Require $G$, an integer $g\geq1$, and a fixed ordering of $V(G)$
\State $Q\gets(\bot,\ldots,\bot)$ \Comment{$g$ empty positions}
\While{some vertex of $G$ is not covered by $Q$}
    \State Let $v$ be the first uncovered vertex in the fixed ordering.
    \State Delete the last entry of $Q$.
    \State Insert $v$ at the beginning of $Q$.
\EndWhile
\State \Return $Q$
\end{algorithmic}

Each pass through the loop counts as one insertion and
leaves $Q$ with exactly $g$ positions. These insertions
modify the proposed schedule; they are not rounds of
the burning process.

If the procedure terminates, select the vertices in the
returned list as sources in their assigned rounds;
leave a round without a source if its position is empty
or its proposed source is already active at the start
of that round. Since the list covers $V(G)$,
Lemma~\ref{lem:weighted-cover-normalization} guarantees
that all vertices are activated by round $g$.

The following lemma adapts the argument of
Lieskovsk\'y~\cite[proof of Theorem~6]{Lieskovsky2025Deterministic}.
We analyze the procedure using groups of vertices
such that inserting any vertex covers its entire group.
While that group remains covered, none of its vertices
can be chosen for another insertion, so the procedure
must choose from other groups.

In the approximation proof below, these groups will
be formed by assigning vertices to sources of an
optimal burning schedule.

\begin{lemma}
\label{lem:queue-coverage}
Let $G$ be a nonempty vertex-weighted graph, and let
$B\geq1$ and $\delta\geq0$ be integers. Suppose $V(G)$
can be partitioned into at most $B$ groups, each assigned
a different label from $\{0,\ldots,B-1\}$. For the group
$C_r$ labeled $r$, assume that
\[
d_w(u,v)\leq2r+\delta
\qquad\text{for all }u,v\in C_r.
\]
Then the queue procedure with $g=h_B+\delta$ positions
covers all vertices after at most $Bh_B$ insertions,
without needing to know these groups or their labels.
\end{lemma}

\begin{proof}
For $r=0,\ldots,B-1$, let
\[
\ell_r=h_B-2r.
\]
These integers are positive by the definition of $h_B$.
A vertex from $C_r$ covers the entire group whenever
its position $j$ satisfies $j\leq\ell_r$, because
\[
g-j\geq g-\ell_r=2r+\delta.
\]
A newly inserted vertex starts in position $1$ and
moves one position to the right at each subsequent
insertion. It therefore continues to cover its group
as long as fewer than $\ell_r$ further insertions
have occurred.

To bound the number of insertions, assign each group
a counter, initially equal to $1$. After each insertion,
reset the counter of the chosen vertex's group to $0$.
For every other group $C_r$, increase its counter
by $1/\ell_r$. These counters are used only in the proof.

If the counter of $C_r$ is less than $1$, it has been
reset, and fewer than $\ell_r$ insertions have occurred
since its last reset. The vertex inserted at that reset
therefore still covers the entire group. Consequently,
immediately before each insertion, the counter of the
chosen vertex's group is at least $1$.

By the definition of $h_B$,
\[
\sum_{r=0}^{B-1}\frac{1}{\ell_r}\leq1.
\]
Suppose that an insertion selects a vertex from $C_r$.
Resetting its counter decreases the sum of all counters
by at least $1$. The increases to the other counters
total at most $1-1/\ell_r$, since the selected counter
receives no increment. Thus each insertion decreases
the sum by at least
\[
\frac{1}{\ell_r}\geq\frac{1}{h_B}.
\]

Initially, the sum is at most $B$, and it always remains
nonnegative. If $Bh_B$ insertions are performed, the sum
is therefore zero. Every counter is then less than $1$,
so all vertices are covered and the procedure stops.
\end{proof}

It remains to decide which list lengths to try and how many
insertions to allow in each run. The following theorem
makes these choices using the preceding lemmas.

\begin{theorem}
\label{thm:improved-general-approximation}
Let $G$ be a nonempty vertex-weighted graph of order
$n$. There is a deterministic algorithm that, after
reading the input weights, constructs a legal burning
schedule in $O(n^4)$ time and $O(n^2)$ space.
If $n\geq2$, its completion round $T$ satisfies
\begin{equation}
\label{eq:improved-general-guarantee}
\begin{aligned}
T
&\leq
\min\left\{
n,\;
h_{b_w(G)}
+\min\{w_{\max}-w_{\min},\,2b_w(G)-3\}
\right\}\\
&\leq
\min\left\{
n,\;
\lfloor\alpha b_w(G)\rfloor
+\min\{w_{\max}-w_{\min},\,2b_w(G)-3\}
\right\}.
\end{aligned}
\end{equation}
In particular, the algorithm has approximation ratio at most
$\alpha+2<4.314$ for arbitrary positive integer vertex weights
and at most $\alpha<2.314$ for uniform vertex weights.
If $n=1$, the algorithm returns the one-round schedule.
\end{theorem}

\begin{proof}
If $n=1$, select the only vertex in round $1$.
Assume henceforth that $n\geq2$, and fix an ordering
of $V(G)$ to make all choices deterministic.

\smallskip
\noindent
\textit{The algorithm.}
We keep as an initial solution the trivial schedule
that selects the first inactive vertex in the fixed
ordering in each round until all vertices are active.
This schedule completes within $n$ rounds.

For each $B=2,\ldots,n$, in increasing order, we
consider two runs of the queue procedure. In each run, we write $g$ for the length of its list of proposed sources. Each run
starts with a new list whose positions are all empty
and uses the fixed ordering restricted to the vertices
of the graph on which it is run. A run succeeds as
soon as its list covers every vertex of that graph.
We allow at most $Bh_B$ insertions: if any vertex
remains uncovered after the last permitted insertion,
we stop the run and discard its list.

The first run takes advantage of a small difference
between the largest and smallest vertex weights.
The second handles vertices of weight at least $B$
separately, giving a guarantee that does not depend
on this difference.

In the first run, apply the queue procedure to $G$,
using the distance $d_w$ and a list of length
\[
g=h_B+w_{\max}-w_{\min}.
\]
The proposed number of rounds for this run is $g$.

In the second run, we seek a cover of $L_B\cup Q_B$
and reserve additional rounds for fire to reach
the remaining vertices of $G$. Here $L_B$ and $Q_B$
are the sets defined before
Lemma~\ref{lem:light-source-cover}.
Let $G_B$ be the graph consisting of $G[L_B]$
together with the vertices of $Q_B$ added as isolated
vertices, all with their inherited weights.
If $L_B\neq\varnothing$, define
\[
M_B=\max_{v\in L_B}w(v),
\qquad
\delta_B=M_B-\min_{v\in L_B}w(v).
\]
If $L_B=\varnothing$, set $M_B=\delta_B=0$.
Apply the queue procedure to $G_B$, using the distance
$d_w^{G_B}$ and a list of length
\[
g=h_B+\delta_B.
\]
For a successful run, the returned list specifies
proposed sources in $G$ for rounds $1,\ldots,g$.
We allow a further $M_B$ rounds for propagation,
with no source selections during these additional
rounds. The proposed number of rounds for this
run is therefore $g+M_B$.

Skip any run whose proposed number of rounds is at least $n$.
Among the successful runs, retain one with the fewest proposed
rounds, breaking ties in favor of the first encountered. For each
$B$, consider the run on $G$ before the run on $G_B$. If no run
succeeds, return the trivial schedule. Otherwise, for each nonempty position $j$ of the retained list, select the proposed vertex in round $j$ if it is inactive in $G$ at the start of that round. Make no other source selections.

\smallskip
\noindent
\textit{Validity of the schedule.}
Let $Q=(q_1,\ldots,q_g)$ be the final list returned by a successful
run of the queue procedure. If position $j$ of $Q$ contains a
vertex $q_j$, the schedule on $G$ selects $q_j$ in round $j$ if it
is inactive at the start of that round. Thus the schedule is legal,
and every such $q_j$ is active by round $j$. Consequently, every
vertex $v$ with $d_w(q_j,v)\leq g-j$ is active by round $g$.

In the first run, the list covers all of $G$, so the schedule
completes by round $g$. In the second run, the list covers
$L_B\cup Q_B$ in $G_B$. Every path in $G_B$ is also a path of
the same weight in $G$, so all vertices of $L_B\cup Q_B$ are
active in $G$ by round $g$. Each remaining vertex has a neighbor
$u\in L_B$ and is therefore active by round $g+w(u)\leq g+M_B$.
Thus the schedule obtained from the second run completes by round $g+M_B$. If no run succeeds, the trivial schedule activates at least
one new vertex per round and completes within $n$ rounds.

\smallskip
\noindent
\textit{Approximation guarantee.}
Consider the value $B=b_w(G)$, and fix an optimal
burning schedule on $G$. Since $n\geq2$, we have
$2\leq B\leq n$, so this value is among those considered
by the algorithm. We use the sources of this optimal
schedule to form the groups required by
Lemma~\ref{lem:queue-coverage}.

For the first run, assign each vertex $v\in V(G)$
to one source $x_i$, selected in round $i$ of the
optimal schedule, such that $d_w(x_i,v)\leq B-i$.
Such a source exists because the schedule activates
every vertex by round $B$. The vertices assigned
to each source form a group, which we label
$r=B-i$. These groups partition $V(G)$ into at
most $B$ groups with distinct labels in
$\{0,\ldots,B-1\}$.

Let $a$ and $c$ belong to a group with label $r$
and associated source $x_i$. By parts~(1) and~(2)
of Proposition~\ref{prop:weighted-distance-properties},
\[
\begin{aligned}
d_w(a,c)
&\leq d_w(a,x_i)+d_w(x_i,c)\\
&=d_w(x_i,a)+w(a)-w(x_i)+d_w(x_i,c)\\
&\leq 2r+w_{\max}-w_{\min}.
\end{aligned}
\]
Thus these groups satisfy the hypotheses of
Lemma~\ref{lem:queue-coverage} with
$\delta=w_{\max}-w_{\min}$. The first run, if
performed, therefore succeeds within the allowed
$Bh_B$ insertions. Its proposed number of rounds
is $h_B+w_{\max}-w_{\min}$.

For the second run, we use the same optimal schedule
to partition $L_B\cup Q_B$. For each $v\in L_B$,
Lemma~\ref{lem:light-source-cover} provides a source
$x_i\in L_B$, selected in round $i$, such that
$d_w^{G[L_B]}(x_i,v)\leq B-i$. Assign $v$ to one
such source. The same lemma shows that every vertex
of $Q_B$ is selected as a source in the optimal
schedule; give each of these vertices a group
containing only itself.

As before, label each nonempty group by $r=B-i$,
where $i$ is the round in which its associated
source is selected. These groups partition
$L_B\cup Q_B$, and their labels are distinct
members of $\{0,\ldots,B-1\}$, since at most one
source is selected in each round.

For vertices $a,c$ in a group associated with
a source $x_i\in L_B$, the same distance calculation
within $G[L_B]$ gives
\[
\begin{aligned}
d_w^{G_B}(a,c)
&\leq d_w^{G[L_B]}(x_i,a)+w(a)-w(x_i)
      +d_w^{G[L_B]}(x_i,c)\\
&\leq 2r+\delta_B.
\end{aligned}
\]
Here both distances from $x_i$ are at most $r$,
and $w(a)-w(x_i)\leq\delta_B$ because both vertices
belong to $L_B$. Each group arising from $Q_B$
contains only one vertex and therefore also
satisfies the required distance bound.
Lemma~\ref{lem:queue-coverage}, now with
$\delta=\delta_B$, shows that the second run,
if performed, succeeds within $Bh_B$ insertions.

The proposed number of rounds for this run is
$h_B+\delta_B+M_B$. If $L_B\neq\varnothing$,
every weight in $L_B$ lies between $1$ and $B-1$.
Hence $M_B\leq B-1$ and $\delta_B\leq B-2$, giving
$\delta_B+M_B\leq2B-3$. If $L_B=\varnothing$,
the sum is zero, so this bound still holds.
Thus the second run proposes at most $h_B+2B-3$
rounds.

For either run, if it is skipped, its proposed
number of rounds is at least $n$, so the trivial
schedule already satisfies that run's bound.
The algorithm retains the successful list with
the fewest proposed rounds and uses the trivial
schedule if none succeeds. Together with the
validity argument above, the two bounds therefore
give
\[
T\leq
\min\left\{
n,\;
h_{b_w(G)}
+\min\{w_{\max}-w_{\min},\,2b_w(G)-3\}
\right\}.
\]
This proves the first inequality in
\eqref{eq:improved-general-guarantee}.
Lemma~\ref{lem:queue-length-bound} gives
$h_{b_w(G)}\leq\lfloor\alpha b_w(G)\rfloor$,
which proves the second inequality.

For arbitrary positive integer weights, the bound
$2b_w(G)-3\leq2b_w(G)$ gives an approximation ratio
of at most $\alpha+2<4.314$. For uniform weights,
$w_{\max}-w_{\min}=0$, so the approximation ratio
is at most $\alpha<2.314$.

\smallskip
\noindent
\textit{Running time and space.}
While reading the weights, store $\min\{w(v),n\}$ for each vertex
and record $\min\{w_{\max}-w_{\min},n\}$ using the original weights.
We count subsequent operations on words of $O(\log(n+1))$ bits.
Every run performed has list length less than $n$, so by
Lemma~\ref{lem:weight-truncation} we may use the stored weights
and cap distances at $n$ in all coverage tests. We compute the
distance matrix for $G$ once. For each $B$, we construct $G_B$
by scanning the graph and compute its distance matrix.
Floyd--Warshall takes $O(n^3)$ time per matrix.

Fix one of the two runs for $B$, and let $g$ denote the length of
its list. Thus $g=h_B+w_{\max}-w_{\min}$ for the run on $G$ and
$g=h_B+\delta_B$ for the run on $G_B$. Suppose that $c$ is inserted at step $i$. For an arbitrary vertex $v$, let $d$ be the distance from $c$ to $v$ in the graph used for this run. The new entry has radius $g-1$, which decreases
by one at each subsequent insertion. Hence, if $d<g$, the last step
at which this entry covers $v$ is $i+g-1-d$. After each insertion, for every vertex $v$, we store the largest
such value over all entries inserted so far in the current run.
If no entry has yet covered $v$, we store $-\infty$.
At the end of insertion step $k$, the vertex $v$ is covered exactly
when its stored value is at least $k$. A scan of the distance matrix
row for $c$ updates all these values, and a scan of the vertices
then finds the first uncovered vertex, if one remains. Thus each
insertion takes $O(n)$ time. The two runs together make at most $2Bh_B=O(B^2)$ insertions,
so the queue operations take $O(nB^2)$ time for each $B$.

To compute $h_B$, we test the integers from $2B-1$ to $3B-2$ in
increasing order until the sum in \eqref{eq:queue-threshold} is at
most one. For each candidate, we add the $B$ terms exactly, without
reducing the fractions. Each partial denominator is a product of at
most $B$ integers of size at most $3B$, and each partial sum is at
most $B$. Its numerator and denominator therefore occupy $O(B)$
words. Adding the next term $1/s$ to $p/q$ gives $(ps+q)/(qs)$
and takes $O(B)$ word operations, since $s$ fits in one word.
Testing all $B$ candidates thus takes $O(B^3)$ time. Summing this
cost, the distance computations, and the queue updates over
$B=2,\ldots,n$ gives $O(n^4)$ time. The final simulation takes
$O(n^2+m)$ additional time: we scan the vertices in each round
and each vertex's adjacency list only when it transmits.
We store the distance matrix for $G$ and only one auxiliary matrix
at a time, so the total space is $O(n^2)$ words.

\end{proof}

A simpler deterministic algorithm based on greedy selection
of proposed sources achieves an approximation ratio of $5$
in $O(n^3)$ time and $O(n^2)$ space. We present this algorithm
and its analysis in the appendix; see
Theorem~\ref{thm:five-approximation}.

\subsection{A 2-approximation algorithm for forests}
\label{subsec:forest-approximation}

We now give a $2$-approximation algorithm for vertex-weighted
forests. The algorithm relies on finding a smallest set of
vertices from which every vertex can be reached within a
prescribed propagation time. Selecting these vertices as
proposed sources in successive rounds then bounds the
completion time by the size of the set plus the propagation
time.

\begin{definition}[Weighted-distance domination]
\label{def:weighted-distance-domination}
Let $G$ be a nonempty vertex-weighted graph, and let $h$ be
a nonnegative integer. A set $D\subseteq V(G)$ is an
\emph{$h$-weighted-distance dominating set} if
\[
V(G)=\bigcup_{x\in D}N_w(x,h).
\]
The \emph{$h$-weighted-distance domination number}
$\gamma_h^w(G)$ is the minimum cardinality of such a set.
\end{definition}

For a nonempty vertex-weighted forest $F$, a nonnegative
integer $h$, and a vertex $v\in V(F)$, define
\[
I_h(v)=\{x\in V(F):d_w(x,v)\leq h\}.
\]
Thus $I_h(v)$ consists of the possible sources from which
fire can reach $v$ within $h$ rounds of propagation.
A set $D$ is $h$-weighted-distance dominating if and only
if it intersects every set $I_h(v)$.

Each set $I_h(v)$ induces a connected subtree of $F$.
The following lemma uses this structure to find a minimum
$h$-weighted-distance dominating set, applying the classical
greedy algorithm for choosing vertices that intersect every
subtree in a given family; see
Jansen~\cite[Section~2]{Jansen2017HittingPaths}.

\begin{lemma}
\label{lem:forest-weighted-domination}
Let $F$ be a nonempty vertex-weighted forest of order
$n$, and let $h\geq0$ be an integer. The minimum size $\gamma_h^w(F)$ of an $h$-weighted-distance dominating set equals the
largest number of sets that can be chosen from
\[
\{I_h(v):v\in V(F)\}
\]
so that no two chosen sets share a vertex. For $0\leq h<n$, a minimum such dominating set and a maximum family of pairwise disjoint sets can be found in $O(n^2)$ time and $O(n^2)$ space after reading the input weights.
\end{lemma}

\begin{proof}
A set $D$ is an $h$-weighted-distance dominating set
if and only if it intersects every set $I_h(v)$.
We will construct such a set $D$ together with
$|D|$ pairwise disjoint sets from the stated family.
These disjoint sets will show that fewer vertices
cannot suffice, since every dominating set must
contain a different vertex from each of them.

\smallskip
\noindent
\textit{Construction and optimality.}
First, each $I_h(v)$ induces a connected subtree
of $F$. Indeed, it contains $v$, and if
$x\in I_h(v)$, then every vertex $y$ on the unique
path from $x$ to $v$ satisfies
$d_w(y,v)\leq d_w(x,v)\leq h$. Thus the entire
path belongs to $I_h(v)$.

Fix an ordering of $V(F)$, and root each component
at its first vertex in this ordering. The depth of
a vertex is its ordinary distance from the root
of its component. For each $v$, let $t(v)$ be the
vertex of $I_h(v)$ closest to the root. Since
$I_h(v)$ is connected, this vertex is unique and
lies on the path from the root to every vertex
of $I_h(v)$.

Start with $D=\varnothing$ and a list containing
all sets $I_h(v)$. The list will contain precisely
the sets that have not yet been intersected by $D$.
At each step, choose a set $I_h(v)$ on the list
for which $t(v)$ has greatest depth, breaking ties
by the fixed vertex ordering. Add $t(v)$ to $D$,
record the chosen set $I_h(v)$, and remove every
set containing $t(v)$ from the list. Repeat until
the list is empty.

The key point is that this step removes every
remaining set that intersects the chosen set.
To see this, suppose that a set $I_h(u)$ still
on the list intersects the chosen set $I_h(v)$
at a vertex $z$. Both $t(u)$ and $t(v)$ lie on
the path from the root of their component to $z$.
By our choice of $I_h(v)$, the vertex $t(v)$ is
at least as deep as $t(u)$. Hence $t(v)$ lies on
the path from $t(u)$ to $z$. This path is contained
in $I_h(u)$, so $I_h(u)$ contains $t(v)$ and is
removed. Consequently, every set recorded at a
later step is disjoint from $I_h(v)$.

At termination, $D$ intersects every set $I_h(v)$
and is therefore an $h$-weighted-distance dominating
set. Each step adds a new vertex to $D$, because
the chosen set contains no previously selected
vertex. Thus the construction records exactly
$|D|$ pairwise disjoint sets. Every dominating
set must contain at least $|D|$ vertices to
intersect these sets, so $D$ is minimum.
Conversely, any pairwise disjoint family has at
most $|D|$ members, since $D$ intersects every
member. The recorded family is therefore maximum,
proving the claimed equality.

\smallskip
\noindent
\textit{Running time and space.}
Assume now that $h<n$. While reading the input
weights, store $\min\{w(v),n\}$ for each vertex $v$.
By Lemma~\ref{lem:weight-truncation}, this replacement
preserves every set $I_h(v)$. We also store all
distances at least $n$, including infinite
distances, as $n$, since they all exceed $h$.

We first construct a distance table with one entry
for each ordered pair of vertices, initially set
to $n$. For each vertex $x$, traverse its component
starting at $x$, recording distance zero at $x$.
When moving from a vertex $u$ to an unvisited
neighbor $v$, add the stored weight of $u$ to the
distance recorded at $u$, and store $n$ if the
result is at least $n$. Since paths in a forest
are unique, the resulting entry for $(x,v)$ is
$\min\{d_w(x,v),n\}$. Entries for vertices outside
the component of $x$ remain equal to $n$.

Each traversal takes $O(n)$ time, since a forest
has fewer than $n$ edges. Including initialization,
the complete table therefore takes $O(n^2)$ time
and space to construct. The roots and vertex
depths can be computed in $O(n)$ time.

The table lets us test membership in any set
$I_h(v)$ in constant time: a vertex $x$ belongs
to this set exactly when the entry for $(x,v)$
is at most $h$. For each $v$, scan these entries
and choose the member of smallest depth to obtain
$t(v)$. Computing all vertices $t(v)$ takes
$O(n^2)$ time.

To implement the greedy construction, represent
each set $I_h(v)$ by its index $v$ and record
whether it remains on the list. At each step,
one scan of the remaining indices finds a set
whose vertex $t(v)$ has greatest depth. A second
scan removes every set $I_h(u)$ for which the
table entry for $(t(v),u)$ is at most $h$.
Each step takes $O(n)$ time, and there are at
most $n$ steps because the chosen set is removed
at every step. Thus the greedy construction
also takes $O(n^2)$ time.

The distance table uses $O(n^2)$ space, and
the depths, vertices $t(v)$, list markers, and
recorded choices use $O(n)$ additional space.
All stored distances and indices use
$O(\log(n+1))$ bits. Under the same computational
model as the preceding approximation algorithm,
the total bounds are therefore $O(n^2)$ time
and $O(n^2)$ space after reading the input weights.
\end{proof}

The preceding lemma allows us to find a minimum weighted-distance
dominating set for a prescribed radius. In classical graph burning,
Bonato, Janssen, and Roshanbin~\cite[Theorem~2.12 and Lemma~2.13]{Bonato2016How}
used distance domination to bound the burning number. Bonato and
Kamali~\cite{BonatoKamali2019} used a common covering radius to
obtain a $2$-approximation on trees. For vertex-weighted forests,
we now show how to choose the radius so that using the centers
as proposed sources gives the same approximation guarantee.

\begin{theorem}
\label{thm:weighted-forest-two-approximation}
Let $F$ be a nonempty vertex-weighted forest of order
$n$. There is a deterministic algorithm that constructs
a legal burning schedule completing within
\[
\min\{n,\;2b_w(F)-1\}
\]
rounds. For $n\geq2$, after reading the input weights,
the algorithm runs in $O(n^2\log n)$ time and uses
$O(n^2)$ space. If $n=1$, it returns the one-round
schedule.
\end{theorem}

\begin{proof}
If $n=1$, select the sole vertex in round $1$.
Assume henceforth that $n\geq2$, and fix an ordering
of $V(F)$ to make all choices deterministic.

\smallskip
\noindent
\textit{The algorithm.}
We choose the smallest integer $r\in\{0,\ldots,n-1\}$
such that
\begin{equation}
\label{eq:forest-approximation-test}
\gamma_r^w(F)\leq r+1.
\end{equation}
This condition ensures that at most $r+1$ proposed
sources suffice to cover $F$ by weighted neighborhoods
of radius $r$. Such a radius always exists:
$V(F)$ itself is an $(n-1)$-weighted-distance
dominating set of size $n$.

As the radius increases, weighted neighborhoods can
only grow, so the minimum number of vertices needed
to dominate $F$ cannot increase. Therefore, once
\eqref{eq:forest-approximation-test} holds, it holds
for every larger radius. We find the smallest
suitable radius by binary search, using
Lemma~\ref{lem:forest-weighted-domination} to compute
the domination number for each radius tested.

Once $r$ is found, apply the same lemma to obtain
a minimum $r$-weighted-distance dominating set.
Write its vertices in the fixed order as
$D=\{x_1,\ldots,x_s\}$, where
$s=\gamma_r^w(F)\leq r+1$.

If $s+r\geq n$, return the schedule that selects
the first inactive vertex in the fixed ordering
in each round until all vertices are active.
Otherwise, use $x_1,\ldots,x_s$ as proposed sources
in rounds $1,\ldots,s$. In round $i$, select $x_i$
if it is inactive at the start of the round;
otherwise, select no source. After round $s$,
make no further selections.

\smallskip
\noindent
\textit{Validity of the schedule.}
Consider the schedule based on $D$. Each vertex
$x_i$ is active by its assigned round $i$: it is
either selected in that round or was already active
at its start. Hence every vertex of $D$ is active
by round $s$.

By the definition of $D$, every vertex of $F$ can
be reached from some vertex of $D$ within $r$
rounds of propagation. Thus all vertices are active
by round $s+r$. The source choices are legal because
a vertex is selected only when it is inactive at
the start of its assigned round.

The alternative schedule completes within $n$
rounds, since each round before completion activates
at least one previously inactive vertex. The
algorithm therefore returns a legal schedule
completing within $\min\{n,s+r\}$ rounds.

\smallskip
\noindent
\textit{Approximation guarantee.}
By Lemma~\ref{lem:weighted-cover-normalization},
the vertices of $F$ can be covered by $b_w(F)$
weighted neighborhoods, each of radius at most
$b_w(F)-1$. Their centers therefore form a
$(b_w(F)-1)$-weighted-distance dominating set
of size at most $b_w(F)$. Consequently,
\[
\gamma_{b_w(F)-1}^w(F)\leq b_w(F).
\]
Thus $b_w(F)-1$ satisfies
\eqref{eq:forest-approximation-test} and lies in
the range of radii considered, since
$1\leq b_w(F)\leq n$.
By the minimality of $r$, we have
$r\leq b_w(F)-1$. Together with $s\leq r+1$,
this gives
\[
s+r\leq2r+1\leq2b_w(F)-1.
\]
Since the returned schedule completes within
$\min\{n,s+r\}$ rounds, the claimed bound follows.

\smallskip
\noindent
\textit{Running time and space.}
Construct the distance table, component roots, and vertex depths
from Lemma~\ref{lem:forest-weighted-domination} once in $O(n^2)$
time and space. For each tested radius $h$ and each vertex $v$, let $t(v)$ be the
vertex of minimum depth among those vertices $x$ with
$d_w(x,v)\leq h$. We find $t(v)$ by scanning the column for $v$
in the distance table. Computing all $t(v)$ in this way and then
applying the greedy construction of the lemma takes $O(n^2)$
time per radius.
Binary search requires $O(\log n)$ tests, and one final application
at radius $r$ gives the set $D$. The schedule simulation from the proof of Theorem~\ref{thm:improved-general-approximation} takes
$O(n^2+m)=O(n^2)$ time on a forest. Reusing the same storage for
successive radii gives $O(n^2\log n)$ total time and $O(n^2)$
space after reading the weights.

\end{proof}

\subsection{An exact algorithm for burning proper interval graphs}
\label{subsec:proper-interval-exact}

For classical graph burning, the diameter of a connected
interval graph determines its burning number up to an
additive constant of one~\cite{KareReddy2019}. Nevertheless,
computing the exact value remains NP-hard even for connected
proper interval graphs~\cite{AntonyEtAl2024}. We give an exact
algorithm for vertex-weighted burning on this class, using
the interval structure of weighted neighborhoods.

\begin{definition}
\label{def:proper-interval-ordering}
An ordering $v_1,\ldots,v_n$ of $V(G)$ is a
\emph{proper interval ordering} if, whenever $i<j<k$ and
$v_iv_k\in E(G)$, both $v_iv_j$ and $v_jv_k$ belong to $E(G)$.
A graph is a \emph{proper interval graph} if it admits such
an ordering.
\end{definition}

\begin{lemma}
\label{lem:proper-interval-weighted-balls}
Let $v_1,\ldots,v_n$ be a proper interval ordering of a
vertex-weighted graph $G$. For every $x\in V(G)$ and every
nonnegative integer $r$, the weighted neighborhood $N_w(x,r)$
consists of consecutive vertices in this ordering. Moreover,
if a path $P$ from $u$ to $v$ satisfies $w(P)=d_w(u,v)$,
then its vertex indices are strictly increasing or strictly
decreasing.
\end{lemma}

\begin{proof}
Fix $x=v_s$ and a nonnegative integer $r$. Suppose that
$v_t\in N_w(x,r)$ with $s<t$, and choose a path $P$ from
$x$ to $v_t$ with $w(P)\leq r$. For any $s<j<t$, let
$v_b$ be the first vertex of $P$ whose index is at least
$j$, and let $v_a$ be its predecessor. Since $a<j\leq b$
and $v_av_b\in E(G)$, the proper interval ordering condition
implies that $v_a$ is adjacent to $v_j$.

Following $P$ from $x$ to $v_a$ and then taking the edge
$v_av_j$ gives a path to $v_j$. Because the destination's
weight is excluded, this path has the same weight as the
initial segment of $P$ ending at $v_b$. Its weight is
therefore at most $w(P)\leq r$, so $v_j\in N_w(x,r)$.
The same argument with the ordering reversed applies
when $t<s$. Hence $N_w(x,r)$ consists of consecutive
vertices.

Now let $P$ be a path from $u$ to $v$ satisfying
$w(P)=d_w(u,v)$. If its vertex indices are neither
strictly increasing nor strictly decreasing, then some
internal vertex has an index larger than both of its
neighbors along $P$ or smaller than both.
Among these three vertices, one of the path edges joins
the vertices with smallest and largest indices.
The proper interval ordering condition therefore makes
the two neighbors of the internal vertex adjacent.
Removing the internal vertex and joining its neighbors
gives a path with the same endpoints and decreases its
weight by the positive weight of the removed vertex.
This contradicts $w(P)=d_w(u,v)$ and proves the second
assertion.
\end{proof}

The preceding lemma allows us to view the neighborhoods
in Lemma~\ref{lem:weighted-cover-normalization} as intervals
in the vertex ordering. We use this structure to search
for a cover from left to right by dynamic programming,
keeping track of which radii have been used and how far
the cover extends.

For the exact algorithms in this subsection and
Corollary~\ref{cor:path-forest-exact}, we use a unit-cost word RAM
and measure space in words. For a prescribed bound of $B$ rounds,
words of $\Theta(B+\log(n+1))$ bits suffice to index the subset
table and store the computed distances. When finding an optimal
schedule, the largest value of $B$ tested is $b_w(G)$.

\begin{theorem}
\label{thm:proper-interval-exact}
Let $G$ be a nonempty vertex-weighted proper interval graph
of order $n$. An optimal burning schedule can be found in
\[
O\bigl(n^2+b_w(G)2^{b_w(G)}\bigr)\text{ time}
\quad\text{and}\quad
O\bigl(n^2+2^{b_w(G)}\bigr)\text{ space}.
\]
For a prescribed integer $1\leq B\leq n$, one can decide
whether $b_w(G)\leq B$ and, if so, construct a legal burning
schedule completing within $B$ rounds in
\[
O(n^2+B2^B)\text{ time}
\quad\text{and}\quad
O(nB+2^B+n+m)\text{ space}.
\]
In both cases, the running time is measured after reading
the input weights.
\end{theorem}

\begin{proof}
Find a proper interval ordering $v_1,\ldots,v_n$ in
$O(n+m)$ time~\cite{Corneil2004ProperInterval}.
If $G$ is disconnected, find such an ordering in each
component and concatenate the resulting orders.
We first describe the algorithm for a prescribed
integer $1\leq B\leq n$, and then explain how to reuse
its computations to find an optimal schedule.

\smallskip
\noindent
\textit{The decision algorithm and its correctness.}
By Lemma~\ref{lem:weighted-cover-normalization}, it suffices
to determine whether $V(G)$ can be covered using at most
one weighted neighborhood of each radius $0,\ldots,B-1$.
Lemma~\ref{lem:proper-interval-weighted-balls} allows us
to write
\[
N_w(x,r)=\{v_j:L_r(x)\leq j\leq R_r(x)\}.
\]
For now, assume that these endpoints are known.
Their efficient computation is described in
Appendix~\ref{app:proper-interval-implementation}.

A prefix of length $p$ consists of the vertices
$v_1,\ldots,v_p$, with $p=0$ representing the empty
prefix. For each radius $r$ and each $0\leq p\leq n$,
define
\begin{equation}
\label{eq:interval-prefix-extension}
H_r(p)=
\max\bigl(\{p\}\cup
\{R_r(x):x\in V(G),\ L_r(x)\leq p+1\}\bigr).
\end{equation}
Thus $H_r(p)$ is the longest prefix that can be covered
by adding at most one radius-$r$ neighborhood to an
already covered prefix of length $p$. The condition
$L_r(x)\leq p+1$ ensures that any extension leaves no
uncovered vertex between the old prefix and the new
neighborhood. In particular, $H_r(n)=n$.

For each set $S\subseteq\{0,\ldots,B-1\}$, let $F(S)$
be the largest prefix length that can be covered using
at most one neighborhood of each radius in $S$.
We compute these values by the recurrence
\begin{equation}
\label{eq:interval-subset-recurrence}
\begin{aligned}
F(\varnothing)&=0,\\
F(S)&=\max_{r\in S}
H_r\bigl(F(S\setminus\{r\})\bigr)
\qquad(S\neq\varnothing).
\end{aligned}
\end{equation}
For each possible last radius $r$, the expression on
the right first covers a longest prefix using the
other radii and then extends it with a radius-$r$
neighborhood.

We verify that this recurrence gives $F(S)$.
Every expression on the right describes a cover using
radii in $S$, so it is at most $F(S)$.
For the reverse inequality, put $p=F(S)$ and choose
a family of neighborhoods attaining this value.
Since $S$ is nonempty, a neighborhood centered at
$v_1$ shows that $p\geq1$.

Choose a neighborhood $N_w(x,r)$ in the family that
contains $v_p$. The other neighborhoods cover every
vertex preceding $v_{L_r(x)}$, because none of these
vertices belongs to $N_w(x,r)$. Hence
$L_r(x)-1\leq F(S\setminus\{r\})$.
Also, $R_r(x)\geq p$.
This neighborhood is therefore among those considered
in $H_r(F(S\setminus\{r\}))$, giving
$H_r(F(S\setminus\{r\}))\geq p=F(S)$.
This proves the recurrence.

Evaluate the entries in increasing order of $|S|$,
so that every entry needed on the right-hand side
has already been computed. The decision criterion is
\[
b_w(G)\leq B
\quad\Longleftrightarrow\quad
F(\{0,\ldots,B-1\})=n.
\]

The values $F(S)$ determine how many initial vertices can
be covered. To identify the neighborhoods achieving these
values, record for each nonempty set $S$ a radius $r$
attaining the maximum in
\eqref{eq:interval-subset-recurrence}.
If $F(S)>F(S\setminus\{r\})$, also record a vertex whose
radius-$r$ neighborhood gives this extension.

If $F(\{0,\ldots,B-1\})=n$, start with
$S=\{0,\ldots,B-1\}$ and an empty family of neighborhoods.
At each step, add the neighborhood recorded for $S$,
if any, to this family, and remove the recorded radius
$r$ from $S$. Repeat until $S$ is empty.
The resulting family covers $V(G)$ and contains at most
one neighborhood of each radius $0,\ldots,B-1$.

The order in which these neighborhoods extend the
prefix need not be their order in the burning
schedule. A recovered neighborhood of radius $r$
determines a proposed source in round $B-r$.
Leave any round without a proposed source empty.
In each assigned round, select the proposed vertex
only if it is inactive at the start of that round.
Lemma~\ref{lem:weighted-cover-normalization} then
guarantees that this legal schedule completes
within $B$ rounds.

\smallskip
\noindent
\textit{Running time and space.}
Appendix~\ref{app:proper-interval-implementation}
shows how to compute distances from any one vertex
in $O(n)$ time and use these computations to construct
all tables $H_r$, together with centers attaining
their strict extensions, in $O(n^2+nB)$ time and
$O(nB+n+m)$ space.
The same appendix gives an $O(nB)$-time procedure
for converting the recovered source positions into
an explicit legal schedule, using $O(n)$ additional
space.

There are $2^B$ entries $F(S)$, and each considers
at most $B$ choices of radius.
Evaluating the recurrence and recording these choices
therefore takes $O(B2^B)$ time and $O(2^B)$ space.
Recovering the proposed source positions takes
$O(B)$ time.
Since $B\leq n$, these costs give the stated time
and space bounds for the decision algorithm.

\smallskip
\noindent
\textit{Finding an optimal schedule.}
By Lemma~\ref{lem:weight-truncation}, replace every
weight larger than $n$ by $n$ and keep these weights
fixed throughout the computation.
Construct the tables $H_r$ and their recorded centers
for all $0\leq r<n$ in $O(n^2)$ time and space,
using the appendix construction with $B=n$.

Starting with $F(\varnothing)=0$, test
$B=1,2,\ldots,n$ in increasing order.
At step $B$, introduce radius $B-1$.
Since $F(S)$ depends only on the radii in $S$,
retain all previously computed entries and compute
only those for sets containing the new radius,
in increasing order of their size.

Stop at the first value of $B$ for which
$F(\{0,\ldots,B-1\})=n$, and recover a legal schedule
as above. Such a value exists because $n$ rounds
always suffice. The decision criterion shows that
this first successful value is $B=b_w(G)$.

Each subset of $\{0,\ldots,b_w(G)-1\}$ is processed
once, with at most $b_w(G)$ choices considered
for each entry. The subset computation therefore
takes $O(b_w(G)2^{b_w(G)})$ time and
$O(2^{b_w(G)})$ space.
Schedule reconstruction takes $O(nb_w(G))$ time,
which is at most $O(n^2)$.
Including preprocessing gives the claimed
optimization bounds.
\end{proof}

When every vertex has weight one, the same algorithm finds
an optimal ordinary burning schedule on a proper interval
graph in $O(n^2+b(G)2^{b(G)})$ time. On general graphs, deciding whether $b(G)\leq B$ is
$\mathrm{W}[2]$-complete when parameterized by
$B$~\cite[Theorem~3.1]{KobayashiOtachi2022}.

For path forests, the same algorithm finds an optimal
burning schedule in
\[
O\bigl(nb_w(G)+b_w(G)2^{b_w(G)}\bigr)\text{ time}
\quad\text{and}\quad
O\bigl(nb_w(G)+2^{b_w(G)}\bigr)\text{ space}.
\]
The improvement comes from computing all neighborhood
endpoints for each radius in $O(n)$ time.
The full statement, including the bounds for the decision
problem, and its proof appear in
Corollary~\ref{cor:path-forest-exact} in the appendix.

\section{Conclusion and open problems}
\label{sec:conclusion}

The main open problem is whether every connected graph of order $n$
can be fully activated within $\lceil\sqrt{nw_{\max}}\rceil$ rounds
(Conjecture~\ref{conj:1}). We proved this bound for graphs with a
Hamiltonian path. For general connected graphs, comparison with an
unweighted subdivision of a spanning tree gives the asymptotically
sharp upper bound $(1+o(1))\sqrt{nw_{\max}}$ when $n\to\infty$ and
$w_{\max}=o(n)$. To prove the finite bound in full, it suffices to
consider trees of order $n$ in which every vertex has the same
weight $W$, with $1\leq W<n$. The case $W=1$ is the classical
burning number conjecture. A natural next case beyond paths is
a spider, a tree with exactly one vertex of degree at least three.
Bonato and Lidbetter proved that every spider of order $n$ can be
burned in at most $\lceil\sqrt{n}\rceil$ rounds in the ordinary
model~\cite{BonatoLidbetter2019}. Does every vertex-weighted
spider $T$ of order $n$ satisfy
$b_w(T)\leq\lceil\sqrt{nw_{\max}}\rceil$?

For ordinary graph burning,
Lieskovsk\'y~\cite{Lieskovsky2025Deterministic} gave a deterministic
polynomial-time $\alpha$-approximation, where
$\alpha=2e^2/(e^2-1)$. His result also applies when all vertices
have the same delay. The analysis uses the fact that if a source can reach two vertices within $r$ rounds, then either vertex can reach the
other within $2r$ rounds. With unequal delays, a vertex that receives
fire quickly may take many rounds to pass it on. For arbitrary
vertex weights, our algorithm achieves an approximation ratio of at
most $\alpha+2$. Can a deterministic polynomial-time algorithm
achieve a ratio of at most $\alpha$ for arbitrary positive integer
vertex weights?

Our exact algorithm for proper interval graphs takes time exponential
in the burning number. For ordinary burning on a connected interval
graph of diameter $d$, the optimum is either
$\lceil\sqrt{d+1}\rceil$ or $\lceil\sqrt{d+1}\rceil+1$~\cite{KareReddy2019}.
This bound gives a simple way to construct a schedule. One can find
a shortest path of length $d$ such that every vertex outside the
path has a neighbor on it. Burning the path optimally and allowing
one more round therefore gives a schedule within one round of the
optimum. With vertex delays, that final transmission can take
arbitrarily many rounds. Moreover, even on the complete graph $K_n$
with $n\geq3$, reducing one vertex weight from $n$ to $1$ while
keeping all other weights equal to $n$ reduces the burning number
from $n$ to $2$. The maximum directed weighted distance is $n$ in
both cases. Can the interval ordering and the individual vertex
weights be used to construct, in polynomial time, a burning schedule
of at most $b_w(G)+C$ rounds for every connected vertex-weighted
proper interval graph $G$, where $C$ is an absolute constant?

\section*{Use of Generative AI}

The authors used ChatGPT (OpenAI) to assist in designing the
algorithm for proper interval graphs and in developing its correctness
proof in Section~\ref{subsec:proper-interval-exact}. The authors take
full responsibility for the algorithm and its proof.

\appendix

\section{Additional algorithmic results}
\label{app:additional-algorithms}

This section supplements the algorithms in
Section~\ref{sec:algorithms}.
We give a faster approximation algorithm for general graphs,
provide the implementation details for
Theorem~\ref{thm:proper-interval-exact}, and obtain improved
running-time and space bounds for its application to path forests.

\subsection{A cubic-time 5-approximation}
\label{app:five-approximation}

The following algorithm gives a faster alternative to the
algorithm of Theorem~\ref{thm:improved-general-approximation},
with a weaker approximation guarantee.
As in the algorithm of Bonato and Kamali~\cite{BonatoKamali2019}
for ordinary graph burning, each greedy step chooses an uncovered
vertex as a proposed source.
For each completion time we test, we also include the vertices
identified by Lemma~\ref{lem:light-source-cover} as proposed
sources, since none of their neighbors can transmit fire in time.

\begin{theorem}
\label{thm:five-approximation}
Let $G$ be a nonempty vertex-weighted graph of order $n$.
There is a deterministic algorithm that, after reading
the input weights, constructs a legal burning schedule
in $O(n^3)$ time and $O(n^2)$ space. If $n\geq2$, the schedule completes within
\[
\min\{n,\;5b_w(G)-5\}
\]
rounds. If $n=1$, it completes in one round.
\end{theorem}

\begin{proof}
If $n=1$, select the only vertex in round $1$.
Assume henceforth that $n\geq2$, so $b_w(G)\geq2$.
Fix an ordering of $V(G)$ to make all choices
deterministic.

\smallskip
\noindent
\textit{The algorithm.}
We test $B=2,\ldots,n$ in increasing order.
For each $B$, compute the sets $L_B$ and $Q_B$
defined before Lemma~\ref{lem:light-source-cover}.
Recall that $L_B$ consists of the vertices of
weight at most $B-1$, and $Q_B$ consists of the
vertices outside $L_B$ with no neighbor in $L_B$.

We construct a set $C\subseteq L_B$ whose weighted
neighborhoods of radius $3B-4$ cover $L_B$ within
$G[L_B]$. Initially, let $C=\varnothing$ and mark
every vertex of $L_B$ as uncovered.
While an uncovered vertex remains, choose the first
such vertex $c$ in the fixed ordering, add it to $C$,
and mark every vertex $v\in L_B$ with
$d_w^{G[L_B]}(c,v)\leq3B-4$ as covered.
Continue until all vertices of $L_B$ are covered.

If $|C|+|Q_B|>B$, proceed to the next value of $B$.
Otherwise, accept this value, put $s=|C|+|Q_B|$,
and stop testing further values.
The proposed number of rounds is $s+4B-5$.
If this number is at least $n$, return the trivial
schedule that selects the first inactive vertex
in the fixed ordering in each round until all
vertices are active.

Otherwise, list the vertices of $C\cup Q_B$ in
the fixed ordering and assign them to rounds
$1,\ldots,s$, one per round.
In each assigned round, select the specified
vertex as a source if it is inactive at the start
of that round; otherwise, select no source.
Make no further source selections after round $s$.

\smallskip
\noindent
\textit{Validity of the schedule.}
The source-selection rule gives a legal schedule.
Every vertex of $C\cup Q_B$ is active by round $s$,
since it is either selected in its assigned round
or is already active when that round begins.

By the construction of $C$, every vertex of $L_B$
lies within directed weighted distance $3B-4$
of some vertex of $C$, along a path in $G[L_B]$.
These paths also belong to $G$, so every vertex
of $L_B$ is active by round $s+3B-4$.
By the definition of $Q_B$, each vertex outside
$L_B\cup Q_B$ has a neighbor $u\in L_B$.
Since $w(u)\leq B-1$, this neighbor transmits
no later than round
$s+(3B-4)+(B-1)=s+4B-5$.
Thus the schedule completes within the proposed
number of rounds. The trivial schedule completes
within $n$ rounds.

\smallskip
\noindent
\textit{Approximation guarantee.}
We show that the test succeeds when $B=b_w(G)$.
By Lemma~\ref{lem:light-source-cover}, the vertices
of $L_B$ can be covered by at most $B-|Q_B|$
weighted neighborhoods of radius $B-1$ within
$G[L_B]$. We will show that each of these
neighborhoods contains at most one vertex of $C$.

Let $a,b$ belong to one such neighborhood,
with center $x\in L_B$.
By parts~(1) and~(2) of
Proposition~\ref{prop:weighted-distance-properties},
applied within $G[L_B]$,
\[
\begin{aligned}
d_w^{G[L_B]}(a,b)
&\leq d_w^{G[L_B]}(a,x)+d_w^{G[L_B]}(x,b)\\
&=d_w^{G[L_B]}(x,a)+w(a)-w(x)
  +d_w^{G[L_B]}(x,b)\\
&\leq 2(B-1)+(B-1)-1\\
&=3B-4.
\end{aligned}
\]
The last inequality uses the radius of the
neighborhood, together with $w(a)\leq B-1$
and $w(x)\geq1$.

If two vertices of $C$ belonged to the same
neighborhood, the one chosen first would have
marked the other as covered, preventing its
later selection. Hence each neighborhood contains
at most one vertex of $C$.
Since these neighborhoods cover $L_B$ and therefore
also cover $C$, we obtain $|C|\leq B-|Q_B|$.
Thus $B=b_w(G)$ passes the acceptance test.

The algorithm therefore accepts a value of $B$
no larger than $b_w(G)$.
For the first accepted value, we also have $s\leq B$,
so the validity argument gives a completion round
of at most
\[
\min\{n,\;s+4B-5\}
\leq
\min\{n,\;5b_w(G)-5\},
\]
as required.

\smallskip
\noindent
\textit{Running time and space.}
We count arithmetic operations and comparisons
on integers with $O(\log(n+1))$ bits as constant-time
operations, and measure space in memory locations
of this size.

During the initial reading of the input weights,
store $\min\{w(v),n\}$ for each vertex $v$.
For every tested value $B\leq n$, this preserves
the set $L_B$ and the weights of all its vertices.
It therefore also preserves $Q_B$ and every
distance within $G[L_B]$.
We retain exact finite distances, since the
radius $3B-4$ used by the greedy construction
may exceed $n$.

To compute the required distances for all values
of $B$, we maintain a single matrix on $V(G)$.
Initialize
\[
D(u,v)=
\begin{cases}
0, & u=v,\\
\min\{w(u),n\}, & uv\in E(G),\\
+\infty, & \text{otherwise}.
\end{cases}
\]
Initially, the matrix records minimum path weights
when no internal vertices are allowed.
We gradually allow more internal vertices,
using the Floyd--Warshall updates.

Sort the vertices in nondecreasing order of their
stored weights, breaking ties by the fixed ordering.
This takes $O(n\log n)$ time.
When a vertex $z$ is processed, perform
\[
D(u,v)\leftarrow
\min\{D(u,v),\,D(u,z)+D(z,v)\}
\]
for every ordered pair $u,v\in V(G)$.
The second term combines a path from $u$ to $z$
with a path from $z$ to $v$, allowing $z$ to serve
as a new internal vertex.
At every stage, the matrix gives minimum path
weights under the stored weights, with internal
vertices restricted to those already processed.
The endpoints may be any vertices of $G$.

Before constructing $C$ for a given value of $B$,
process all vertices of $L_B$ that have not yet
been processed. The permitted internal vertices
are then exactly those in $L_B$.
Consequently, for $u,v\in L_B$, we have
$D(u,v)=d_w^{G[L_B]}(u,v)$, since the weights
of these vertices have not changed.

The sets $L_B$ grow as $B$ increases, so each
vertex is processed at most once.
Processing one vertex requires $O(n^2)$ matrix
updates, giving $O(n^3)$ time for all distance
computations together.

For each value of $B$, computing $L_B$ and $Q_B$
takes $O(n+m)$ time.
To construct $C$, finding the first uncovered
vertex and marking the vertices it covers each
take $O(n)$ time using the matrix entries.
Each selection marks at least the selected vertex
as covered, so there are at most $n$ selections.
Thus constructing $C$ takes $O(n^2)$ time.
Since $G$ is simple, the remaining work for each
value of $B$ is also $O(n^2)$, and over all tested
values it takes $O(n^3)$ time.

Finally, construct the explicit legal schedule
by simulating the chosen source positions,
or the trivial schedule, for at most $n$ rounds.
Check source eligibility before processing the
transmissions in each round.
When a vertex is first activated, record its
transmission round using its stored weight.
Scanning the vertex states in each round takes
$O(n^2)$ time in total.
Inspecting adjacency lists when vertices transmit
takes $O(m)$ additional time, since each vertex
transmits at most once.
This simulation agrees with the original weights
through round $n$: a vertex of weight at least $n$
cannot transmit within these rounds under either
weight function.

The matrix uses $O(n^2)$ space.
The graph representation, stored weights, vertex
ordering, sets, and simulation data fit within
the same bound.
Every finite matrix entry is at most $n(n-1)$,
because a minimum-weight path can be chosen
without repeated vertices and all stored weights
are at most $n$.
Infinite distances are represented by a separate
marker. Thus all numerical entries and intermediate
sums use $O(\log(n+1))$ bits.
The complete algorithm therefore runs in $O(n^3)$
time and uses $O(n^2)$ space.
\end{proof}

\subsection{Implementation details for
Theorem~\ref{thm:proper-interval-exact}}
\label{app:proper-interval-implementation}

We give the implementation details used in the proof of
Theorem~\ref{thm:proper-interval-exact}.
Fix an integer $1\leq B\leq n$ and the proper interval
ordering $v_1,\ldots,v_n$ obtained there.
We show how to construct the tables $H_r$ from
\eqref{eq:interval-prefix-extension} in
$O(n^2+nB)$ time and $O(nB+n+m)$ space.
Whenever $H_r(p)>p$, we also record a center whose
radius-$r$ neighborhood extends the covered prefix
from $p$ to $H_r(p)$.
We then describe how to convert the proposed source
choices obtained in the main proof into a legal
schedule in $O(nB)$ additional time and $O(n)$
additional space.

By Lemma~\ref{lem:weight-truncation}, replace every
weight larger than $B$ by $B$.
This preserves all weighted neighborhoods of radii
$0,\ldots,B-1$, and hence all tables $H_r$ needed
for the decision problem.
It also preserves activation times through round $B$:
a vertex whose weight changes cannot transmit by
that round under either weight function.
For the computations below, $w$ denotes this truncated
weight function.
For optimization, apply the construction with $B=n$
once and retain the resulting tables throughout
the successive decision tests.

\smallskip
\noindent
\textit{Distances and neighborhood endpoints.}
For each $j$, let $a_j$ be the smallest index of
a vertex in $N[v_j]$. These indices can be found
in $O(n+m)$ time by scanning the adjacency lists.
They are nondecreasing: if $j<k$ and $a_k<a_j$,
then $a_k<j<k$, and the edge $v_{a_k}v_k$ forces
$v_{a_k}v_j\in E(G)$, contrary to the definition
of $a_j$.

Fix a vertex $v_s$. By
Lemma~\ref{lem:proper-interval-weighted-balls},
every minimum-weight path from $v_s$ to a vertex
$v_j$ with $j>s$ has increasing vertex indices.
Its final edge therefore comes from a neighbor
$v_h$ with $s\leq h<j$.
The neighbors of $v_j$ in this range are precisely
those with $\max\{s,a_j\}\leq h<j$, so
\begin{equation}
\label{eq:proper-interval-distance-scan}
d_w(v_s,v_j)=
\min_{\max\{s,a_j\}\leq h<j}
\bigl(d_w(v_s,v_h)+w(v_h)\bigr),
\qquad j>s.
\end{equation}
Start with $d_w(v_s,v_s)=0$ and interpret an empty
minimum as $+\infty$.

We compute these distances in increasing order of $j$.
To evaluate the minimum efficiently, maintain a
double-ended queue, which supports insertion and
deletion at either end in constant time.
Each stored index $h$ is accompanied by the value
$d_w(v_s,v_h)+w(v_h)$.
The queue is initially empty.

Before computing the distance to $v_j$, insert the
new index $j-1$, whose distance has already been
computed. First remove indices from the back of
the queue while their values are no smaller than
the value for $j-1$, and then place $j-1$ at the
back. Each removed index can be discarded permanently:
the new index gives a value at least as small and,
being larger, remains in the allowed range at
least as long.

Next, remove indices from the front while they
are smaller than $\max\{s,a_j\}$.
Such indices cannot become eligible again, because
the left endpoint of the allowed range never
decreases.
After these updates, the stored indices belong
to the required range, and both their indices
and their values increase from front to back.
The value at the front gives the minimum in
\eqref{eq:proper-interval-distance-scan}.
If the queue is empty, the distance is $+\infty$.

Each index is inserted once and removed at most
once, so the distances to all vertices to the
right of $v_s$ are computed in $O(n)$ time.
Applying the same procedure to the reversed
ordering computes all distances to the left
in another $O(n)$ time.

By the interval property of the weighted neighborhoods,
the distances from $v_s$ are nondecreasing as we move
away from it on either side.
Starting with both endpoints at $s$, increase the
radius from $0$ to $B-1$ and move each endpoint
outward while the next vertex has distance at
most the current radius.
Each endpoint passes over at most $n$ vertices.
Thus all endpoints $L_r(v_s)$ and $R_r(v_s)$ for
$0\leq r<B$ are obtained in $O(n+B)$ time.

\smallskip
\noindent
\textit{Construction of the tables $H_r$.}
We construct these tables without storing all
distances or neighborhood endpoints.
For each radius $r$, create a table indexed by
$1,\ldots,n$, initially containing zeros.
The entry at position $j$ will store the largest
right endpoint of any radius-$r$ neighborhood whose
left endpoint is $j$, together with a center
attaining that endpoint.

Process the vertices $x$ one at a time.
Compute the distances from $x$ and its neighborhood
endpoints as described above.
For each radius $r$, compare $R_r(x)$ with the
entry at position $L_r(x)$ in the corresponding
table. If it is larger, replace that entry and
record $x$ as its center.
After these updates, discard the distances and
endpoints computed for $x$.

Once all vertices have been processed, scan each
table from left to right, retaining the largest
right endpoint seen so far and a center attaining it.
After positions $1,\ldots,p+1$ have been scanned,
this gives the largest right endpoint among
neighborhoods with left endpoint at most $p+1$.
Taking its maximum with $p$ gives $H_r(p)$.
Whenever $H_r(p)>p$, retain the corresponding center
for use in determining the proposed sources.
Set $H_r(n)=n$; no center is needed when the prefix
does not grow.

Processing all vertices takes $O(n^2+nB)$ time,
and the final scans take $O(nB)$ time.
The tables use $O(nB)$ space, while the distances,
endpoints, and queue for the current vertex use
$O(n)$ space, since $B\leq n$.
Including the graph and the indices $a_j$, the
preprocessing therefore uses $O(nB+n+m)$ space.
For $B=n$, these bounds become $O(n^2)$ time
and space, as required for optimization.

\smallskip
\noindent
\textit{Construction of a legal schedule.}
The main proof recovers at most one proposed source
for each round $1,\ldots,B$.
To determine explicitly which proposed sources
are selected, process them in chronological order.
For each vertex $v$, let $A(v)$ record the earliest
activation time supplied by the sources retained
so far, initially $A(v)=+\infty$.

For a proposed source $x$ in round $i$, omit the
selection if $A(x)<i$.
Otherwise, retain it, compute the distances from
$x$, and replace $A(v)$ by
$\min\{A(v),i+d_w(x,v)\}$ for every vertex $v$.
The strict comparison with $i$ checks whether
$x$ is active at the start of the round.
In particular, activation by transmission during
round $i$ does not prevent its selection in that
round.

Each retained source requires $O(n)$ time for
the distance computation and the updates.
There are at most $B$ such sources, so this step
takes $O(nB)$ time and $O(n)$ additional space.
The weights used for the preprocessing may remain
truncated: as noted above, this does not change
any activation or source selection through round $B$.

Finally, every truncated weight is at most $n$.
A path has at most $n-1$ contributing vertices,
so every finite weighted distance is at most
$n(n-1)$ and uses $O(\log(n+1))$ bits.
The finite activation times stored during
reconstruction are also bounded by $B+n(n-1)$.
Thus these computations have no additional
dependence on the numerical sizes of the original
weights after the input has been read.

\subsection{An exact algorithm for path forests}
\label{app:path-forest-exact}

For path forests, the endpoints of all weighted neighborhoods
of a fixed radius can be computed in linear time by scanning
the path components.
Using this computation in
Theorem~\ref{thm:proper-interval-exact} gives the following
improved running-time and space bounds.

\begin{corollary}
\label{cor:path-forest-exact}
Let $G$ be a nonempty vertex-weighted graph of order $n$
whose components are paths. An optimal burning schedule
can be found in
\[
O\bigl(nb_w(G)+b_w(G)2^{b_w(G)}\bigr)\text{ time}
\quad\text{and}\quad
O\bigl(nb_w(G)+2^{b_w(G)}\bigr)\text{ space}.
\]
For a prescribed integer $1\leq B\leq n$, one can decide
whether $b_w(G)\leq B$ and, if so, construct a legal burning
schedule completing within $B$ rounds in
\[
O(nB+B2^B)\text{ time}
\quad\text{and}\quad
O(nB+2^B)\text{ space}.
\]
In both cases, the running time is measured after reading
the input weights.
\end{corollary}

\begin{proof}
Order the vertices along each path component and concatenate
these orders to obtain a proper interval ordering of $G$.
We use the algorithm from
Theorem~\ref{thm:proper-interval-exact}, with a faster
computation of the neighborhood endpoints.

By Lemma~\ref{lem:weight-truncation}, we may first replace
every weight larger than $n$ by $n$. This preserves the
burning number and every weighted neighborhood of radius
less than $n$, including all those used below.
For the remainder of the proof, $w$ denotes this truncated
weight function.

For each component $v_1,\ldots,v_t$, compute the prefix sums
$P_0=0$ and $P_j=\sum_{h=1}^j w(v_h)$ for $1\leq j\leq t$.
The unique paths in this component give
\[
d_w(v_s,v_j)=
\begin{cases}
P_{j-1}-P_{s-1}, & j\geq s,\\
P_s-P_j, & j<s.
\end{cases}
\]
For a fixed radius $r$, the left endpoint of $N_w(v_s,r)$
is the first index $j\in\{1,\ldots,t\}$ satisfying
$P_j\geq P_s-r$, and its right endpoint is the last index
$j\in\{1,\ldots,t\}$ satisfying
$P_{j-1}\leq P_{s-1}+r$.
Both endpoints are nondecreasing as $s$ increases:
the prefix sums are strictly increasing, and so are
the two thresholds $P_s-r$ and $P_{s-1}+r$.
We can therefore scan the centers from left to right,
maintaining one index for each endpoint and moving it
only to the right. Each index advances at most $t-1$
times, so all endpoints in this component are found in
$O(t)$ time. Processing the components separately gives
$O(n)$ time for each radius, after $O(n)$ time to compute
all prefix sums.

Before constructing the tables $H_r$, convert these local
endpoints to positions in the concatenated ordering by
adding the number of vertices in preceding components.

For a prescribed $B$, these endpoints allow us to construct
the tables $H_r$ from
\eqref{eq:interval-prefix-extension} and record the centers
used for prefix extensions in $O(nB)$ time and space for
$0\leq r<B$. The recurrence
\eqref{eq:interval-subset-recurrence} is unchanged, so
evaluating it takes $O(B2^B)$ time and $O(2^B)$ space.

Once the proposed sources have been identified, the
displayed distance formulas give the distances from each
of them to all vertices in $O(n)$ time; distances to vertices
in other components are $+\infty$. Constructing a legal
schedule as in Theorem~\ref{thm:proper-interval-exact}
therefore takes at most another $O(nB)$ time and $O(n)$
additional space. This proves the stated bounds for the
decision algorithm.

To find an optimal schedule, test $B=1,2,\ldots,n$ in order.
At step $B$, construct only the new table $H_{B-1}$ and
retain all previously computed entries $F(S)$.
Stop at the first value for which
$F(\{0,\ldots,B-1\})=n$; this value is $b_w(G)$.
Thus only the tables for radii $0,\ldots,b_w(G)-1$ are
constructed, taking $O(nb_w(G))$ time and space.
Each subset is processed once, so the dynamic programming
takes $O(b_w(G)2^{b_w(G)})$ time and $O(2^{b_w(G)})$ space.
Constructing the final schedule takes $O(nb_w(G))$
additional time, giving the claimed optimization bounds.

Finally, the truncated weights are at most $n$, so every
prefix sum is at most $n^2$. Hence the distance and endpoint
computations use integers with $O(\log(n+1))$ bits.
\end{proof}

\section{Exact formulas and structural bounds}
\label{sec:ExactFormulas}

We obtain exact formulas for the weighted burning number
of complete multipartite graphs, uniformly weighted paths
and cycles, and paths with alternating weights.
We also derive bounds for paths and cycles with arbitrary
weights and compare the burning number of a tree with
that of a connected subtree.

\subsection{Complete multipartite graphs}
\label{app:complete-multipartite}

In a complete multipartite graph, every vertex is adjacent
to all vertices outside its own part. This allows us to
determine the weighted burning number from the part sizes
and the minimum weight in each part.

\begin{theorem}
\label{thm:complete-multipartite}
Let $G=K_{n_1,\ldots,n_t}$, where $t\geq2$, have nonempty
parts $V_1,\ldots,V_t$ of sizes $n_1,\ldots,n_t$, respectively,
and vertex weights $w\colon V(G)\to\mathbb{Z}_{>0}$.
Write
\[
n=\sum_{j=1}^{t}n_j,
\qquad
a_j=\min_{v\in V_j}w(v)
\quad (1\leq j\leq t).
\]
Relabel the parts, if necessary, so that
$a_1\leq a_2\leq\cdots\leq a_t$. Then
\begin{equation}
\label{eq:complete-multipartite}
b_w(G)=\min\Bigl\{
n,\;\min_{1\leq j\leq t}\max\{n_j,a_j+1\},
\max\{a_2+1,a_1+2\}\Bigr\}.
\end{equation}
\end{theorem}

\begin{proof}
Let $F$ denote the right-hand side of
\eqref{eq:complete-multipartite}.
We first describe three constructions, corresponding
to its three terms, that prove $b_w(G)\leq F$.
In each construction, select a proposed source only
if it is inactive at the start of its assigned round;
otherwise, select no source.
Every proposed source is therefore active by its
assigned round.

First, selecting an inactive vertex in each round
completes the process within $n$ rounds.

Next, fix a part $V_j$ and propose its vertices as
sources in rounds $1,\ldots,n_j$, starting with a
vertex of weight $a_j$.
All vertices of $V_j$ are active by round $n_j$.
The first source transmits in round $a_j+1$,
activating every vertex outside $V_j$ that is
still inactive.
Thus the schedule completes within
$\max\{n_j,a_j+1\}$ rounds.

Finally, propose a vertex of weight $a_2$ in $V_2$
as a source in round $1$, and a vertex of weight
$a_1$ in $V_1$ as a source in round $2$.
These vertices transmit no later than rounds
$a_2+1$ and $a_1+2$, respectively.
Every vertex of $G$ lies outside at least one of
the two parts, so the schedule completes within
$\max\{a_2+1,a_1+2\}$ rounds.
Together, these constructions give $b_w(G)\leq F$.

For the reverse inequality, suppose that a legal
burning schedule completes in $B<F$ rounds.
In particular, $B<\max\{a_2+1,a_1+2\}$.
A path from a source to a different vertex in the
same part must contain an internal vertex in another
part. The starting vertex and this internal vertex
together contribute at least $a_1+a_2$ to its weight.
Since the weights are positive integers,
\[
1+a_1+a_2
\geq \max\{a_2+1,a_1+2\}>B.
\]
Thus, even a source selected in round $1$ cannot
reach a different vertex of its own part by round $B$.

We now consider the sources that transmit by round $B$.
A source $u$ selected in round $i$ does so exactly
when $i+w(u)\leq B$.
Suppose that two such sources lie in distinct parts.
At least one has weight at least $a_2$, giving
$B\geq a_2+1$.
The source selected later is selected no earlier
than round $2$ and has weight at least $a_1$,
giving $B\geq a_1+2$.
Together, these inequalities contradict
$B<\max\{a_2+1,a_1+2\}$.
Consequently, all sources that transmit by round $B$
lie in at most one part.

If no source transmits by round $B$, every vertex
must be selected as a source, so $B\geq n\geq F$,
a contradiction.
Otherwise, let $V_j$ be the part containing all
sources that transmit by round $B$.
A source outside $V_j$ cannot transmit within these
rounds, while a source in $V_j$ cannot reach a
different vertex of $V_j$ by round $B$, as shown above.
Every vertex of $V_j$ must therefore be selected
as a source, giving $B\geq n_j$.
Moreover, a source in $V_j$ transmits by round $B$,
which requires $B\geq a_j+1$.
Hence
\[
B\geq \max\{n_j,a_j+1\}\geq F,
\]
again a contradiction.
It follows that $b_w(G)\geq F$, completing the proof.
\end{proof}

\subsection{Paths and cycles}
\label{app:exact-uniform-cycle-burning-number}

We adapt the counting argument of Bonato, Janssen, and
Roshanbin~\cite{Bonato2016How} for classical burning of
paths and cycles. For uniform vertex weights, counting
the vertices that each source can reach gives an exact
criterion for completing the process within a prescribed
number of rounds.

For a vertex-weight function $w$ and a positive integer
$B$, define
\begin{equation}
\label{eq:path-coverage-capacity-floor}
\operatorname{cap}_w(B)
=
\sum_{r=0}^{B-1}
\left(2\left\lfloor\frac{r}{w_{\max}}\right\rfloor+1\right).
\end{equation}
When every vertex has weight $w_{\max}$, a source with
$r$ rounds available for propagation can reach at most
$2\lfloor r/w_{\max}\rfloor+1$ vertices of a path or cycle.
Thus $\operatorname{cap}_w(B)$ sums these individual
upper bounds over the $B$ possible source rounds.
When $w$ is constant with value $a$, we also write
$\operatorname{cap}_a(B)$ for this quantity.

\begin{theorem}
\label{thm:exact-uniform-cycle-burning-number}
Let $G$ be a vertex-weighted path or cycle of order
$n\geq3$. Then
\[
b_w(G)
\leq
\min\left\{
B\in\mathbb{Z}_{>0}:
\operatorname{cap}_w(B)\geq n
\right\}
\leq
\left\lceil\sqrt{nw_{\max}}\right\rceil.
\]
Equality holds in the first inequality whenever all
vertices have the same weight.
\end{theorem}

\begin{proof}
\textit{Uniform weights.}
Suppose first that every vertex has weight $w_{\max}$,
and fix a positive integer $B$.
A source selected in round $i$ has $B-i$ rounds
available for propagation. It therefore reaches
precisely the vertices within ordinary distance
\begin{equation}
\label{eq:path-source-radius}
r_i=\left\lfloor\frac{B-i}{w_{\max}}\right\rfloor
\end{equation}
by round $B$.
On either a path or a cycle, such a neighborhood
contains at most $2r_i+1$ vertices.
By Lemma~\ref{lem:weighted-cover-normalization},
completion within $B$ rounds therefore requires
\begin{equation}
\label{eq:path-burning-criterion}
\operatorname{cap}_w(B)\geq n.
\end{equation}

We show that this condition is sufficient for a path.
Write $P_n=v_1\cdots v_n$ and construct the source
neighborhoods from left to right.
Let $L$ be the first index not yet covered, initially
$L=1$.
For $i=1,\ldots,B$, as long as $L\leq n$, choose
\[
x_i=v_{\min\{L+r_i,n\}}
\]
as the source for round $i$.
If $L+2r_i\leq n$, its radius-$r_i$ neighborhood is
exactly $\{v_L,\ldots,v_{L+2r_i}\}$, and we replace
$L$ by $L+2r_i+1$.
Otherwise, this neighborhood contains every remaining
vertex $v_L,\ldots,v_n$, and no further sources are needed.

Before each selection, the previously chosen
neighborhoods cover exactly the vertices with indices
less than $L$.
The new source has index at least $L$, so it cannot
have been activated by an earlier source and is legal
to select in its assigned round.
Each step covers $2r_i+1$ new vertices unless fewer
remain. Consequently, whenever
\eqref{eq:path-burning-criterion} holds, the construction
activates all vertices by round $B$.
This proves the exact formula for uniformly weighted
paths.

Deleting one edge of a uniformly weighted cycle gives
a path with the same vertex weights.
Every path in the resulting graph is also a path
in the cycle, so
Lemma~\ref{lem:weighted-cover-normalization} gives
$b_w(C_n)\leq b_w(P_n)$.
The necessary condition
\eqref{eq:path-burning-criterion} also applies to
cycles, so the same exact formula holds for them.

\smallskip
\noindent
\textit{Arbitrary weights.}
Now allow the vertex weights to vary, and define
$\bar w(v)=w_{\max}$ for every $v\in V(G)$.
Increasing the weights cannot decrease the weight
of any path. Hence every weighted neighborhood
under $\bar w$ is contained in the corresponding
neighborhood under $w$.
Lemma~\ref{lem:weighted-cover-normalization} therefore
gives $b_w(G)\leq b_{\bar w}(G)$.
The two weight functions have the same maximum,
so $\operatorname{cap}_{\bar w}(B)=\operatorname{cap}_w(B)$.
Applying the uniform-weight formula proves the
first inequality.

\smallskip
\noindent
\textit{The square-root bound.}
Set $B=\lceil\sqrt{nw_{\max}}\rceil$ and write
$B=qw_{\max}+t$, where $q\geq0$ and $0\leq t<w_{\max}$
are integers.
Grouping the summands in
\eqref{eq:path-coverage-capacity-floor} into $q$
complete blocks of $w_{\max}$ terms and a final
block of $t$ terms gives
\[
\begin{aligned}
\operatorname{cap}_w(B)
&=w_{\max}q^2+(2q+1)t\\
&=\frac{B^2}{w_{\max}}+t-\frac{t^2}{w_{\max}}\\
&\geq\frac{B^2}{w_{\max}}
\geq n.
\end{aligned}
\]
Here $t-t^2/w_{\max}\geq0$ because $0\leq t<w_{\max}$.
Thus this choice of $B$ satisfies the capacity
condition, proving the second inequality.
\end{proof}

Applying the path bound to a Hamiltonian path gives
the following consequence.

\begin{corollary}
\label{cor:hamiltonian-weighted-bound}
Let $G$ be a nonempty vertex-weighted graph of order
$n$ with a Hamiltonian path. Then
\[
b_w(G)
\leq
\min\left\{
B\in\mathbb{Z}_{>0}:
\operatorname{cap}_w(B)\geq n
\right\}
\leq
\left\lceil\sqrt{nw_{\max}}\right\rceil.
\]
In particular, Conjecture~\ref{conj:1} holds for these
graphs with arbitrary positive integer vertex weights.
\end{corollary}

\begin{proof}
For $n=1,2$, we have $b_w(G)=n$, and the least
positive integer $B$ satisfying
$\operatorname{cap}_w(B)\geq n$ is also $n$.
The square-root bound follows directly in these cases.

Assume that $n\geq3$, and let $P$ be a Hamiltonian
path of $G$ with the inherited vertex weights.
Every path in $P$ is also a path in $G$, so
Lemma~\ref{lem:weighted-cover-normalization} gives
$b_w(G)\leq b_w(P)$.
Since $P$ has the same order and maximum vertex
weight as $G$,
Theorem~\ref{thm:exact-uniform-cycle-burning-number}
gives both inequalities.
\end{proof}

\subsection{Paths with alternating weights}
\label{app:alternating-path-capacity}
\label{app:alternating-path-mean-weight}

For alternating weights, the order in which source neighborhoods
are placed along the path affects how many vertices they cover.
We first show that, once this order is fixed, each neighborhood
can be placed to extend the covered prefix as far as possible.
This allows us to obtain an exact formula by choosing the order
of the radii.

\begin{lemma}[Weighted-path extension]
\label{lem:weighted-path-greedy-extension}
Let $P_n=v_1\cdots v_n$ be a nonempty path with positive integer
vertex weights. For each integer $r\geq0$ and each
$c\in\{1,\ldots,n\}$, write
\[
N_w(v_c,r)=\{v_{L_r(c)},\ldots,v_{R_r(c)}\}.
\]
Here $L_r(c)$ and $R_r(c)$ abbreviate
$L_r(v_c)$ and $R_r(v_c)$, respectively.

For $1\leq p\leq n$, define
\[
F_r(p)=\max\{R_r(c):L_r(c)\leq p\leq R_r(c)\},
\]
and set $F_r(n+1)=n$.
Thus $F_r(p)$ is the farthest right endpoint of a radius-$r$
neighborhood containing $v_p$.

The functions $L_r$ and $R_r$ are nondecreasing in $c$, and
$F_r$ is nondecreasing in $p$. For any ordered list of
nonnegative integer radii $r_1,\ldots,r_k$, the recurrence
\[
p_0=0,
\qquad
p_j=F_{r_j}(p_{j-1}+1)
\quad (1\leq j\leq k)
\]
gives the longest prefix obtainable by successively choosing
a radius-$r_j$ neighborhood containing the first uncovered
vertex, stopping once the whole path is covered.
Moreover, neighborhoods with these radii cover $P_n$ if and
only if some ordering of the radii makes the recurrence
reach $n$.
\end{lemma}

\begin{proof}
Put $s_0=0$ and $s_j=\sum_{h=1}^j w(v_h)$.
The unique paths in $P_n$ give
\[
d_w(v_c,v_u)=
\begin{cases}
s_c-s_u, & u<c,\\
0, & u=c,\\
s_{u-1}-s_{c-1}, & u>c.
\end{cases}
\]
Consequently, every weighted neighborhood is an interval.
Its left endpoint is the smallest index $u$ satisfying
$s_u\geq s_c-r$, and its right endpoint is the largest
index $u$ satisfying $s_{u-1}\leq s_{c-1}+r$.
Since the prefix sums and both thresholds increase with $c$,
the functions $L_r$ and $R_r$ are nondecreasing.

The rightmost center satisfying $L_r(c)\leq p$ attains
$F_r(p)$. Indeed, $c=p$ satisfies this inequality, so the
rightmost such center has $c\geq p$. Its neighborhood
therefore contains $v_p$, and monotonicity of $R_r$ shows
that no eligible center has a larger right endpoint.
As $p$ increases, the set of centers satisfying
$L_r(c)\leq p$ can only grow. Hence $F_r$ is nondecreasing.

Suppose that $v_1,\ldots,v_p$ have already been covered.
Adding a radius-$r$ neighborhood containing $v_{p+1}$
extends this prefix at most to $F_r(p+1)$, and a center
attaining this endpoint achieves that extension.
Since $F_r$ is nondecreasing, starting from a shorter
prefix cannot give a longer extension with the same radius.
Induction proves the assertion for a prescribed ordering
of the radii.

Finally, suppose that a family of neighborhoods with the
prescribed radii covers $P_n$. Starting with an empty
prefix, choose an unused neighborhood of this family
containing the first uncovered vertex. Replace it by a
neighborhood of the same radius attaining $F_r$ there.
An unused neighborhood containing that vertex always
exists: each previously used neighborhood from the
original family ends no farther right than the prefix
reached when it was replaced, so it cannot contain the
current first uncovered vertex.

Continue until the entire path is covered, and append
any unused radii. This produces an ordering for which
the recurrence reaches $n$. Conversely, the neighborhoods
chosen by any recurrence reaching $n$ cover $P_n$.
\end{proof}

\begin{theorem}
\label{thm:alternating-path-capacity}
Let $P_n=v_1\cdots v_n$ be a nonempty path with alternating
weights $a,b,a,b,\ldots$ or $b,a,b,a,\ldots$, where
$a$ and $b$ are positive integers with $a\leq b$.
Put $S=a+b$, and let $\delta=1$ if $a<b$ and $w(v_1)=b$,
and $\delta=0$ otherwise.

For an integer $B\geq1$, write
\[
B=qS+t,
\qquad q\geq0,
\qquad 0\leq t<S,
\]
where $q$ and $t$ are integers.
Write $(x)_+=\max\{x,0\}$, and let $m$ be the number of
radii in $\{0,\ldots,B-1\}$ whose remainder modulo $S$
lies in $[a,b)$. Explicitly,
\[
m=q(b-a)+\min\{(t-a)_+,b-a\}.
\]
Define
\begin{equation}
\label{eq:alternating-path-capacity}
\begin{aligned}
\operatorname{cap}_{a,b,\delta}(B)
={}&2Sq^2+(4q+1)t+(t-a)_++(t-b)_+\\
&+\min\{m,B-m+\delta\}.
\end{aligned}
\end{equation}
Then
\[
b_w(P_n)=
\min\bigl\{B\in\mathbb{Z}_{>0}:
\operatorname{cap}_{a,b,\delta}(B)\geq n\bigr\}.
\]
Given $n$, $a$, $b$, and the first vertex weight, the value
$b_w(P_n)$ can be computed in $O(\log n)$ arithmetic
operations. An optimal legal burning schedule can be
constructed in $O(n+B)$ additional operations, where
$B=b_w(P_n)$.
\end{theorem}

\begin{proof}
Assume first that $a<b$, and extend the alternating path
indefinitely to the right. We determine the longest prefix
that can be covered using one neighborhood of each radius
$0,\ldots,B-1$. We then show that this quantity gives the
claimed criterion for the finite path.

\smallskip
\noindent
\textit{Coverage from one neighborhood.}
Suppose that $v_p$ is the first uncovered vertex, and write
the next radius as $r=jS+s$, where $0\leq s<S$.
Following Lemma~\ref{lem:weighted-path-greedy-extension},
choose the rightmost center whose neighborhood contains
$v_p$.

The following table describes this placement.
The center offset is the number of edges from $v_p$ to
the chosen center, which lies at or to the right of $v_p$.
The last column gives the weight of the first uncovered
vertex after the placement; ``opposite'' means the other
weight among $a$ and $b$.
\begin{center}
\small
\setlength{\tabcolsep}{5pt}
\begin{tabular}{@{}lllll@{}}
\toprule
Remainder & First weight & Center offset & New vertices & Next weight\\
\midrule
$0\leq s<a$ & either & $2j$ & $4j+1$ & opposite\\
$a\leq s<b$ & $a$ & $2j$ & $4j+2$ & $a$\\
$a\leq s<b$ & $b$ & $2j+1$ & $4j+3$ & $a$\\
$b\leq s<S$ & either & $2j+1$ & $4j+3$ & opposite\\
\bottomrule
\end{tabular}
\end{center}

To verify the table, a center $2j$ positions to the right
of $v_p$ has directed weighted distance $jS$ back to $v_p$.
Moving the center one position farther adds the weight
opposite to $w(v_p)$, while moving it two positions farther
gives distance $(j+1)S>r$.
This determines whether the center offset is $2j$ or $2j+1$.

From the chosen center, the neighborhood extends $2j$
positions to the right, and one additional position
precisely when $s$ is at least the center's weight.
Adding this rightward reach to the center offset and
counting $v_p$ gives the number of new vertices in the
table. The parity of that number determines the next
uncovered vertex's weight.

\smallskip
\noindent
\textit{Choosing the order of the radii.}
There are $m$ radii whose remainders lie in $[a,b)$.
A radius $r=jS+s$ of this kind contributes $4j+2$ new
vertices, together with one additional vertex if the
first uncovered vertex has weight $b$.
After such a placement, the next uncovered vertex
always has weight $a$.
Each of the remaining $B-m$ radii changes the weight
of the first uncovered vertex to the opposite weight.

At most $m$ placements can therefore receive an additional
vertex. Moreover, except for a possible first placement
when $\delta=1$, each such placement requires an intervening
radius whose remainder lies outside $[a,b)$.
The number of additional vertices is consequently at most
\[
\min\{m,B-m+\delta\}.
\]

This number is attainable. If the first weight is $b$
and a radius with remainder in $[a,b)$ is available,
use one such radius first. The first uncovered vertex
then has weight $a$.
Next, repeatedly use a radius with remainder outside
$[a,b)$ followed by one with remainder inside $[a,b)$,
while both kinds remain available.
Each pair changes the first uncovered weight from
$a$ to $b$ and then uses the additional vertex.
Place any remaining radii last.
This ordering attains exactly the stated maximum.

It remains to sum the contributions that do not depend
on the first uncovered weight.
For $r=jS+s$, these are $4j+1$, $4j+2$, and $4j+3$
in the ranges $[0,a)$, $[a,b)$, and $[b,S)$, respectively.
A complete block of $S$ consecutive radii therefore
contributes $S(4j+2)$.
The first $q$ complete blocks contribute
\[
\sum_{j=0}^{q-1}S(4j+2)=2Sq^2.
\]
In the final block of $t$ radii, each radius contributes
$4q+1$, with one further vertex when its remainder is
at least $a$ and another when it is at least $b$.
This block contributes
$(4q+1)t+(t-a)_++(t-b)_+$.

Adding the maximum number of additional vertices gives
\eqref{eq:alternating-path-capacity}.
Thus $\operatorname{cap}_{a,b,\delta}(B)$ is the longest
prefix obtainable on the infinite path using these radii.

\smallskip
\noindent
\textit{Finite paths and uniform weights.}
Suppose that neighborhoods of radii $0,\ldots,B-1$
cover $P_n$.
By Lemma~\ref{lem:weighted-path-greedy-extension}, some
ordering of these radii makes the greedy placements
cover all $n$ vertices.
Extending the path to the right cannot reduce the
prefix attainable with the same ordering.
Hence $n\leq\operatorname{cap}_{a,b,\delta}(B)$.

Conversely, suppose that
$\operatorname{cap}_{a,b,\delta}(B)\geq n$, and use
an ordering attaining this capacity on the infinite path.
Follow its placements until the finite path is covered.
If an intended center lies beyond $v_n$, replace it
by $v_n$. Since left endpoints are nondecreasing with
the center, this replacement still gives a neighborhood
containing the first uncovered vertex.
It also contains $v_n$, so it covers the entire remaining
suffix. Thus the same radii cover $P_n$.

Assign the center of a radius-$r$ neighborhood as the
proposed source in round $B-r$, leaving unused rounds
empty. The order of placement along the path need not
be the chronological order of source selection.
Lemma~\ref{lem:weighted-cover-normalization} converts
these proposed sources into a legal schedule completing
within $B$ rounds.
Conversely, the same lemma shows that every schedule
completing within $B$ rounds gives a cover with these
radii. This proves the formula when $a<b$.

If $a=b$, then $m=\delta=0$.
On the infinite uniformly weighted path, a radius-$r$
neighborhood extends the covered prefix by
$2\lfloor r/a\rfloor+1$ vertices.
Grouping these contributions into blocks of length
$S=2a$ gives
\[
\operatorname{cap}_{a,a,0}(B)
=\sum_{r=0}^{B-1}
\left(2\left\lfloor\frac{r}{a}\right\rfloor+1\right).
\]
The same finite-path argument therefore proves the
formula in this case as well.

\smallskip
\noindent
\textit{Computation and schedule construction.}
The feasibility condition is nondecreasing in $B$,
and $B=n$ always suffices.
Each evaluation of \eqref{eq:alternating-path-capacity}
uses a constant number of arithmetic operations.
Binary search on $\{1,\ldots,n\}$ therefore finds
$b_w(P_n)$ in $O(\log n)$ arithmetic operations;
the case $n=1$ is immediate.

For $B=b_w(P_n)$ and $a<b$, classify the $B$ radii
by their remainders and arrange them as described above.
This takes $O(B)$ operations.
The center offsets in the table determine each successive
center in constant time, replacing it by $v_n$ if necessary.
Store that center as the proposed source for round $B-r$.
Stop placing neighborhoods once all vertices are covered
and leave the remaining source positions empty.
When $a=b$, use center offset $\lfloor r/a\rfloor$
for each radius instead.

To obtain an explicit legal schedule, simulate rounds
$1,\ldots,B$ using lists of fire arrivals indexed by round.
At the start of each round, select its proposed source
only if it is still inactive, and then process the arrivals
scheduled for that round.
Whenever a vertex $v$ is first activated in round $i$,
schedule an arrival at each neighbor in round $i+w(v)$,
discarding arrivals after round $B$.
Arrivals at already active vertices have no effect.

Each vertex is activated once and schedules at most two
arrivals. Thus the simulation processes $O(n)$ arrivals
over $B$ rounds and takes $O(n+B)$ operations.
Together with the construction of the proposed sources,
this gives the stated schedule-construction bound.
\end{proof}

The exact formula also identifies the leading term of the
burning number when the two weights are fixed.

\begin{corollary}
\label{cor:alternating-path-mean-weight}
For fixed positive integers $a,b$, a path $P_n$ with
alternating vertex weights $a$ and $b$ satisfies
\[
b_w(P_n)=\sqrt{\frac{a+b}{2}\,n}+O(a+b)
\qquad(n\longrightarrow\infty).
\]
Thus its leading term depends on the mean of the two weights.
\end{corollary}

\begin{proof}
Relabel the two weights, if necessary, so that $a\leq b$,
and let $\delta$ be as in
Theorem~\ref{thm:alternating-path-capacity}.
Put $S=a+b$. Formula~\eqref{eq:alternating-path-capacity}
gives
\[
\operatorname{cap}_{a,b,\delta}(B)
=\frac{2B^2}{S}+O(B+S),
\]
with an absolute implied constant.
Indeed, writing $B=qS+t$, the difference between
$2Sq^2+(4q+1)t$ and $2B^2/S$ is $t-2t^2/S=O(S)$.
The two positive-part terms are also $O(S)$, and
the final minimum contributes at most $B$.

Set $B=b_w(P_n)$. For sufficiently large $n$, we have
$B\geq2$, and minimality gives
\[
\operatorname{cap}_{a,b,\delta}(B-1)<n
\leq\operatorname{cap}_{a,b,\delta}(B).
\]
Applying the preceding estimate to both sides yields
\[
B^2=\frac{Sn}{2}+O(SB+S^2).
\]
Since $S$ is fixed and $B\to\infty$, factoring the difference
between $B^2$ and $Sn/2$ and dividing by
$B+\sqrt{Sn/2}$ gives
$B=\sqrt{Sn/2}+O(S)$, as required.
\end{proof}

\subsection{Connected subtrees}
\label{app:connected-subtree-weighted-bound}

For classical graph burning, the burning number of a subtree
is at most that of the whole tree~\cite[Corollary~2.8]{Bonato2016How}.
The following theorem extends this property to vertex-weighted
trees and gives an upper bound in the other direction.
The additional term bounds the time needed for fire to spread
from the subtree to the remaining vertices.

\begin{theorem}
\label{thm:connected-subtree-weighted-bound}
Let $T$ be a vertex-weighted tree and let $S$ be a nonempty
connected subtree with its inherited weights.
For $v\in V(T)\setminus V(S)$, let $g(v)$ be the first vertex
of $S$ on the unique path from $v$ to any vertex of $S$.
Since $T$ is a tree and $S$ is connected, this first vertex
does not depend on the chosen endpoint in $S$.
Set $g(v)=v$ for $v\in V(S)$. Then
\[
b_w(S)\leq b_w(T)
\leq b_w(S)+\max_{v\in V(T)}d_w^T(g(v),v).
\]
\end{theorem}

\begin{proof}
Since $S$ is connected, the unique path in $T$ between
any two vertices of $S$ lies entirely in $S$.
For $x\in V(T)$ and $u\in V(S)$, the path from $x$ to $u$
first reaches $S$ at $g(x)$ and then stays in $S$.
Consequently,
\[
d_w^T(x,u)
=d_w^T(x,g(x))+d_w^S(g(x),u)
\geq d_w^S(g(x),u).
\]

To prove the lower bound, apply
Lemma~\ref{lem:weighted-cover-normalization} to $T$.
It gives vertices $x_1,\ldots,x_{b_w(T)}$ such that every
$u\in V(T)$ satisfies
$d_w^T(x_i,u)\leq b_w(T)-i$ for some index $i$.
Replace each center $x_i$ by $g(x_i)$, keeping its position
in the list.
The preceding inequality shows that, for every $u\in V(S)$,
one of these centers satisfies
$d_w^S(g(x_i),u)\leq b_w(T)-i$.
Thus the corresponding weighted neighborhoods cover $S$.
Applying Lemma~\ref{lem:weighted-cover-normalization} within
$S$ gives $b_w(S)\leq b_w(T)$.
The lemma allows repeated centers, so different vertices
projecting to the same vertex of $S$ cause no difficulty.

For the upper bound, put
\[
D=\max_{v\in V(T)}d_w^T(g(v),v).
\]
This distance is measured from $S$ toward $v$, in the
direction in which the fire must propagate.
Set $t=b_w(S)$, and use
Lemma~\ref{lem:weighted-cover-normalization} to choose
centers $y_1,\ldots,y_t\in V(S)$ whose neighborhoods of
radii $t-1,\ldots,0$ cover $S$.

Fix $v\in V(T)$. Since $g(v)\in V(S)$, there is an
index $i$ such that $d_w^S(y_i,g(v))\leq t-i$.
The unique path from $y_i$ to $v$ passes through $g(v)$,
so
\[
\begin{aligned}
i+d_w^T(y_i,v)
&=i+d_w^S(y_i,g(v))+d_w^T(g(v),v)\\
&\leq t+D.
\end{aligned}
\]
Hence the weighted neighborhoods in $T$ with centers
$y_i$ and radii $t+D-i$, for $1\leq i\leq t$, cover
all vertices of $T$.
Append arbitrary vertices of $T$ for the remaining
$D$ positions.
Lemma~\ref{lem:weighted-cover-normalization} now gives
$b_w(T)\leq t+D=b_w(S)+D$, proving the upper bound.
\end{proof}

\section{Bounds for multidimensional grids}
\label{sec:grid-lower-bounds}

\label{app:multidimensional-grid-bounds}
\label{app:uniform-grid-comparison}
\label{app:balanced-grid-order}

Let $G=P_{n_1}\mathbin{\square}\cdots\mathbin{\square}P_{n_k}$,
where $\square$ denotes the Cartesian product, $k\geq2$,
and $n_j\geq2$ for every $j$.
Write $N=\prod_{j=1}^k n_j$ for the number of vertices.
We identify each vertex with a tuple
$(v_1,\ldots,v_k)$, where $1\leq v_j\leq n_j$.
In these coordinates, ordinary graph distance satisfies
$d_G(u,v)=\sum_{j=1}^k|u_j-v_j|$.
All vertex weights are positive integers.

The lower bound uses the same neighborhood-counting
principle as the argument of Mitsche, Pra{\l}at, and
Roshanbin~\cite[proof of Theorem~1.3]{Mitsche2017Burning}
for ordinary two-dimensional grids.
For the upper bound, we partition the grid into boxes
and use one proposed source near the center of each box.

\begin{theorem}
\label{thm:multidimensional-grid-bounds}
Let $G$ be a vertex-weighted grid with the notation above.
Then
\[
b_w(G)\geq
\left\lceil
\left(\frac{(k+1)!}{2^k}\right)^{1/(k+1)}
N^{1/(k+1)}w_{\min}^{k/(k+1)}
-\frac{k}{2}w_{\min}
\right\rceil
\]
and
\begin{equation}
\label{eq:optimized-grid-upper-bound}
b_w(G)\leq
\min_{r\in\mathbb{Z}_{\geq0}}
\left\{
\prod_{j=1}^k
\left\lceil\frac{n_j}{2r+1}\right\rceil
+krw_{\max}
\right\}.
\end{equation}
\end{theorem}

\begin{proof}
\textit{The lower bound.}
Put $b=b_w(G)$.
By Lemma~\ref{lem:weighted-cover-normalization}, there
are vertices $x_1,\ldots,x_b$ whose weighted neighborhoods
of radii $b-1,\ldots,0$ cover $V(G)$.
Every path with $\ell$ edges has weight at least
$\ell w_{\min}$.
Thus $N_w(x_i,b-i)$ is contained in the ordinary
neighborhood of $x_i$ of radius
$\lfloor(b-i)/w_{\min}\rfloor$.

To bound the sizes of these neighborhoods, write
$\|z\|_1=\sum_{j=1}^k|z_j|$ for $z\in\mathbb{R}^k$,
and define
\[
B_k(r)=
\bigl|\{z\in\mathbb{Z}^k:\|z\|_1\leq r\}\bigr|
\qquad(r\in\mathbb{Z}_{\geq0}).
\]
Every ordinary radius-$r$ neighborhood in $G$ contains
at most $B_k(r)$ vertices.

Place the unit cube $z+[-1/2,1/2]^k$ around each lattice
point counted by $B_k(r)$.
These cubes have disjoint interiors, so their total
volume is $B_k(r)$.
Every point in their union has $\ell_1$-norm at most
$r+k/2$. The union is therefore contained in the real
$\ell_1$-ball of that radius, giving
\[
B_k(r)\leq \frac{2^k}{k!}\left(r+\frac{k}{2}\right)^k.
\]
Here the factor $2^k/k!$ comes from the volumes of the
$2^k$ congruent simplices forming an $\ell_1$-ball.

Since the weighted neighborhoods cover all $N$ vertices,
we obtain
\[
\begin{aligned}
N
&\leq
\sum_{i=1}^{b}
B_k\left(\left\lfloor\frac{b-i}{w_{\min}}\right\rfloor\right)\\
&\leq
\frac{2^k}{k!w_{\min}^k}
\sum_{q=0}^{b-1}
\left(q+\frac{k w_{\min}}{2}\right)^k\\
&\leq
\frac{2^k}{k!w_{\min}^k}
\int_0^b
\left(x+\frac{k w_{\min}}{2}\right)^k\,dx\\
&\leq
\frac{2^k}{(k+1)!w_{\min}^k}
\left(b+\frac{k w_{\min}}{2}\right)^{k+1}.
\end{aligned}
\]
The comparison with the integral holds because the
integrand is increasing.
The last inequality omits the nonnegative term subtracted
when evaluating the integral at its lower endpoint.
Taking $(k+1)$st roots and rearranging gives the claimed
lower bound, with the ceiling justified by the integrality
of $b$.

\smallskip
\noindent
\textit{The upper bound.}
Fix an integer $r\geq0$.
Partition each coordinate path $P_{n_j}$ into consecutive
intervals of $2r+1$ vertices, except that the final
interval may be shorter.
Their Cartesian products partition $V(G)$ into
\[
s=\prod_{j=1}^k
\left\lceil\frac{n_j}{2r+1}\right\rceil
\]
boxes.

Choose a middle vertex of each coordinate interval,
using either middle vertex when there are two.
Every vertex of that interval is at distance at most
$r$ from the chosen vertex.
For each box, let its center be the vertex whose
coordinates are these chosen middle vertices, and
denote the centers by $x_1,\ldots,x_s$.

A vertex $v$ in the box centered at $x_i$ can be reached
from $x_i$ by changing one coordinate at a time.
This gives a path inside the box with at most $kr$ edges.
Each contributing vertex weight is at most $w_{\max}$,
so $d_w(x_i,v)\leq krw_{\max}$.

Use $x_1,\ldots,x_s$ as proposed sources in rounds
$1,\ldots,s$, selecting each vertex only if it is inactive
at the start of its assigned round.
After round $s$, make no further source selections.
All centers are active by round $s$, and propagation
from each center activates its entire box within at most
$krw_{\max}$ further rounds.
Hence $b_w(G)\leq s+krw_{\max}$.

Taking the minimum over $r$ proves
\eqref{eq:optimized-grid-upper-bound}.
In particular, $r=0$ gives the bound $b_w(G)\leq N$.
\end{proof}

For uniform weights, we can compare the constructive
upper bound directly with the optimal completion time.

\begin{corollary}
\label{cor:uniform-grid-comparison}
Suppose that every vertex of $G$ has the same positive
integer weight $w$. Then
\[
b_w(G)\geq
\frac{1}{2^k+k}
\min_{r\in\mathbb{Z}_{\geq0}}
\left\{
\prod_{j=1}^k
\left\lceil\frac{n_j}{2r+1}\right\rceil
+krw
\right\}.
\]
Consequently, for fixed dimension $k$, the upper bound
in \eqref{eq:optimized-grid-upper-bound} is within a
factor $2^k+k$ of $b_w(G)$, independently of the side
lengths and the common weight.
\end{corollary}

\begin{proof}
Put $b=b_w(G)$ and $r=\lfloor(b-1)/w\rfloor$.
Since $d_w(u,v)=w\,d_G(u,v)$, the vertices reached from
any one source by round $b$ lie within ordinary distance
$r$ of that source.
Such a neighborhood is contained in a coordinate box
with at most $\min\{n_j,2r+1\}$ vertices in coordinate $j$.
There are at most $b$ sources, so
\[
N\leq b\prod_{j=1}^k\min\{n_j,2r+1\}.
\]

If $n_j\leq2r+1$, then
$\lceil n_j/(2r+1)\rceil=1$.
Otherwise,
$\lceil n_j/(2r+1)\rceil\leq2n_j/(2r+1)$.
Applying these estimates in every coordinate gives
\[
\prod_{j=1}^k
\left\lceil\frac{n_j}{2r+1}\right\rceil
\leq
\frac{2^kN}{\prod_{j=1}^k\min\{n_j,2r+1\}}
\leq 2^k b.
\]
Also, $krw\leq k(b-1)\leq kb$.
Thus, at this choice of $r$, the expression being minimized
is at most $(2^k+k)b$.
Its minimum is no larger, which proves the result.
\end{proof}

When the ratios between the side lengths and between
the vertex weights remain bounded, the bounds also
determine the order of growth.

\begin{corollary}
\label{cor:balanced-grid-order}
Fix an integer $k\geq2$ and constants $A,\rho\geq1$.
Consider a sequence of vertex-weighted grids
$G=P_{n_1}\mathbin{\square}\cdots\mathbin{\square}P_{n_k}$
with $N\to\infty$ and
\[
\max_j n_j\leq A\min_j n_j,
\qquad
w_{\max}\leq\rho w_{\min}.
\]
Assume also that $w_{\max}=o(N)$. Then
\[
b_w(G)=
\Theta\!\left(
N^{1/(k+1)}w_{\max}^{k/(k+1)}
\right),
\]
where the implicit constants depend only on $k$, $A$,
and $\rho$.
In particular, for uniform weight $w=w(N)=o(N)$,
\[
b_w(G)=
\Theta\!\left(
N^{1/(k+1)}w^{k/(k+1)}
\right),
\]
with implicit constants depending only on $k$ and $A$.
\end{corollary}

\begin{proof}
The lower bound in
Theorem~\ref{thm:multidimensional-grid-bounds}, together
with $w_{\min}\geq w_{\max}/\rho$, gives
\[
b_w(G)\geq
\left(\frac{(k+1)!}{2^k}\right)^{1/(k+1)}
\rho^{-k/(k+1)}
N^{1/(k+1)}w_{\max}^{k/(k+1)}
-\frac{k}{2}w_{\max}.
\]
The ratio of $w_{\max}$ to
$N^{1/(k+1)}w_{\max}^{k/(k+1)}$ is
$(w_{\max}/N)^{1/(k+1)}$, which tends to zero.
Thus the negative term is of smaller order than the
positive term, proving the required lower estimate.

For the upper estimate, choose
\[
r=
\left\lfloor
\left(\frac{N}{2^k w_{\max}}\right)^{1/(k+1)}
\right\rfloor.
\]
Since $w_{\max}=o(N)$, the expression inside the floor
tends to infinity. Hence $r\to\infty$, and rounding
changes its value by a relative $o(1)$.

The condition on the side lengths gives
$\min_j n_j\geq N^{1/k}/A$.
Moreover, $w_{\max}\geq1$ implies
$r=O(N^{1/(k+1)})$.
Consequently,
$(2r+1)/\min_j n_j=O(N^{-1/(k(k+1))})\to0$.
Every ratio $n_j/(2r+1)$ therefore tends to infinity.
Because $k$ is fixed, rounding the number of intervals
in each coordinate introduces only a relative $o(1)$
error:
\[
\prod_{j=1}^k
\left\lceil\frac{n_j}{2r+1}\right\rceil
=(1+o(1))\frac{N}{(2r+1)^k}.
\]

Using this choice of $r$ in
\eqref{eq:optimized-grid-upper-bound}, we obtain
\[
\begin{aligned}
b_w(G)
&\leq
(1+o(1))\frac{N}{(2r+1)^k}+krw_{\max}\\
&=
\left(\frac{k+1}{2^{k/(k+1)}}+o(1)\right)
N^{1/(k+1)}w_{\max}^{k/(k+1)}.
\end{aligned}
\]
This proves the upper estimate and hence the asserted
order of growth.
The uniform-weight case follows by taking $\rho=1$.
\end{proof}

\end{document}